\documentclass[a4paper,11pt]{article}
\usepackage{jinstpub}

\usepackage{amsmath,amssymb}
\usepackage{graphicx}
\usepackage{booktabs}
\usepackage{multirow}
\usepackage{xcolor}
\usepackage{adjustbox}
\usepackage{enumitem}

\newcommand{\ctau}{c\tau}
\newcommand{\mrad}{\,\text{mrad}}
\newcommand{\smm}{\sigma(m)/m}
\newcommand{\Neff}{N_\text{eff}}
\newcommand{\Npix}{N_\text{pix}}

\title{Reconstruction of photophilic axion-like particle decays with the SplitCal electromagnetic calorimeter}

\author[a]{W.~Bonivento}
\author[b,1]{M.~Climescu\note{Corresponding author.}}
\author[b]{K.~Skovpen}
\author[c]{R.~Wanke}
\affiliation[a]{Sezione INFN di Cagliari, Strada provinciale per Sestu, Km 1, 09042 Monserrato CA, Italy}
\affiliation[b]{Ghent University, Proeftuinstraat 86, 9000 Gent, Belgium}
\affiliation[c]{University of Mainz, Institute for Physics, Staudingerweg 7, 55128 Mainz, Germany}

\emailAdd{matclim@cern.ch}

\abstract{Axion-like particles (ALPs) that couple to photons are a generic extension of the Standard Model. Their decay to two photons leaves no track, so the decay vertex, the invariant mass and the direction to the target must all be measured by the electromagnetic calorimeter. We present the reconstruction of such decays with the SplitCal, a lead--scintillator sampling calorimeter instrumented with high-precision layers and equipped with a 1\,m air gap which enhances a lever arm thus allowing for shower directionality reconstruction. Starting from the digitised SiPM signals, the reconstruction finds the photons, measures their energies and directions, and fits the decay vertex and the invariant mass without any assumption on the parent mass, its lifetime or the number of photons. In a full Geant4 simulation, 95.7\% of photons between 1 and 150\,GeV are found, with an energy resolution of $8.2\%/\sqrt{E}\oplus1.5\%\oplus64\,\text{MeV}/E$ up to 40\,GeV. For ALPs of 0.5--1.5\,GeV decaying 12--63\,m upstream of the calorimeter, a vertex is reconstructed in 81--97\% of the events with both photons in acceptance, with a longitudinal resolution of 2.9--13\,m and a transverse resolution of 54--119\,mm, and a mass resolution of 8.5--26\%. The decay-length and mass resolutions of all benchmarks follow a single function of the photon direction resolution and the opening angle.}


\begin{document}
\maketitle
\flushbottom

\section{Introduction}
\label{sec:intro}

Feebly interacting particles with masses between the MeV and the GeV scale are the target of a new generation of experiments~\cite{Alekhin:2015byh,Feng:2026grm}. Among them, axion-like particles (ALPs) that couple to photons decay to two photons~\cite{Dobrich:2015jyk,Crivelli:2025vzz}. Experiments such as the SHiP experiment at the ECN3 facility of the CERN SPS~\cite{SHiP:2018xqw,SHiP:2023ecn3,SHiP:2025ica} will search for such decays. A fully neutral final state leaves no track: the decay vertex, the invariant mass and the extrapolation of the parent momentum to the target, which are the main handles against background, must all be measured by the electromagnetic calorimeter.

The SplitCal concept~\cite{Bonivento:2018splitcal} consists of a lead--scintillator sampling calorimeter in which high-precision layers measure the transverse position of a shower at several depths, so that its direction can be reconstructed. In the configuration studied here, the high-precision layers are separated by a 1\,m air gap, which increases the lever arm for the direction without adding absorber or channels~\cite{Bonivento:2018splitcal}. Prototypes of the calorimeter have been studied in test beams~\cite{Climescu:2025thesis,Climescu:2026ichep} and the concept was adopted by SHiP~\cite{Climescu:2026ichep}. A first detector-level study of ALP decays in this calorimeter~\cite{Climescu:2026cascade} used simple estimators of the cluster direction and the vertex to evaluate the selection efficiency.

This paper presents a complete reconstruction of two-photon decays in SplitCal, from the digitised SiPM signals to the decay vertex and the invariant mass, and its performance in a full simulation. Three principles hold throughout. The reconstruction makes no assumption on the parent mass, its lifetime or decay position, the number of photons, or timing. Simulation truth is used only to evaluate the performance and, on a dedicated training sample, for the calibration. Every choice was made on a validation sample, and the numbers quoted were obtained once, on an independent test sample. The simulated readout includes the saturation of the SiPM pixels and its correction, which set the main limits at high photon energy.

Section~\ref{sec:detector} describes the detector, the simulation and the readout model, and section~\ref{sec:reco} the reconstruction. Sections~\ref{sec:single}--\ref{sec:vertex} give the performance for single photons, photon pairs and the decay vertex and mass, and section~\ref{sec:selection} the variables used to select decays. Section~\ref{sec:limits} discusses robustness and limitations and section~\ref{sec:outlook} the outlook.

\section{Detector, simulation and readout}
\label{sec:detector}

\subsection{Calorimeter}
\label{sec:calo}

As SplitCal is meant to be used first within SHiP, its coordinate system is used in this study, with its origin at the target, with $z$ along the beam and $y$ vertical. The calorimeter front face is at $z=95.56$\,m. Its transverse size is $4.32\times6.48$\,m$^2$, made of $2\times3$ modules of $2.16\times2.16$\,m$^2$. Each sampling layer consists of 3\,mm of lead and 10\,mm of plastic scintillator bars. The active layers alternate between two views: in H layers the scintillator elements are horizontal and measure $y$, in V layers they are vertical and measure $x$.

\begin{figure}[htbp]
  \centering
  \includegraphics[width=0.49\textwidth]{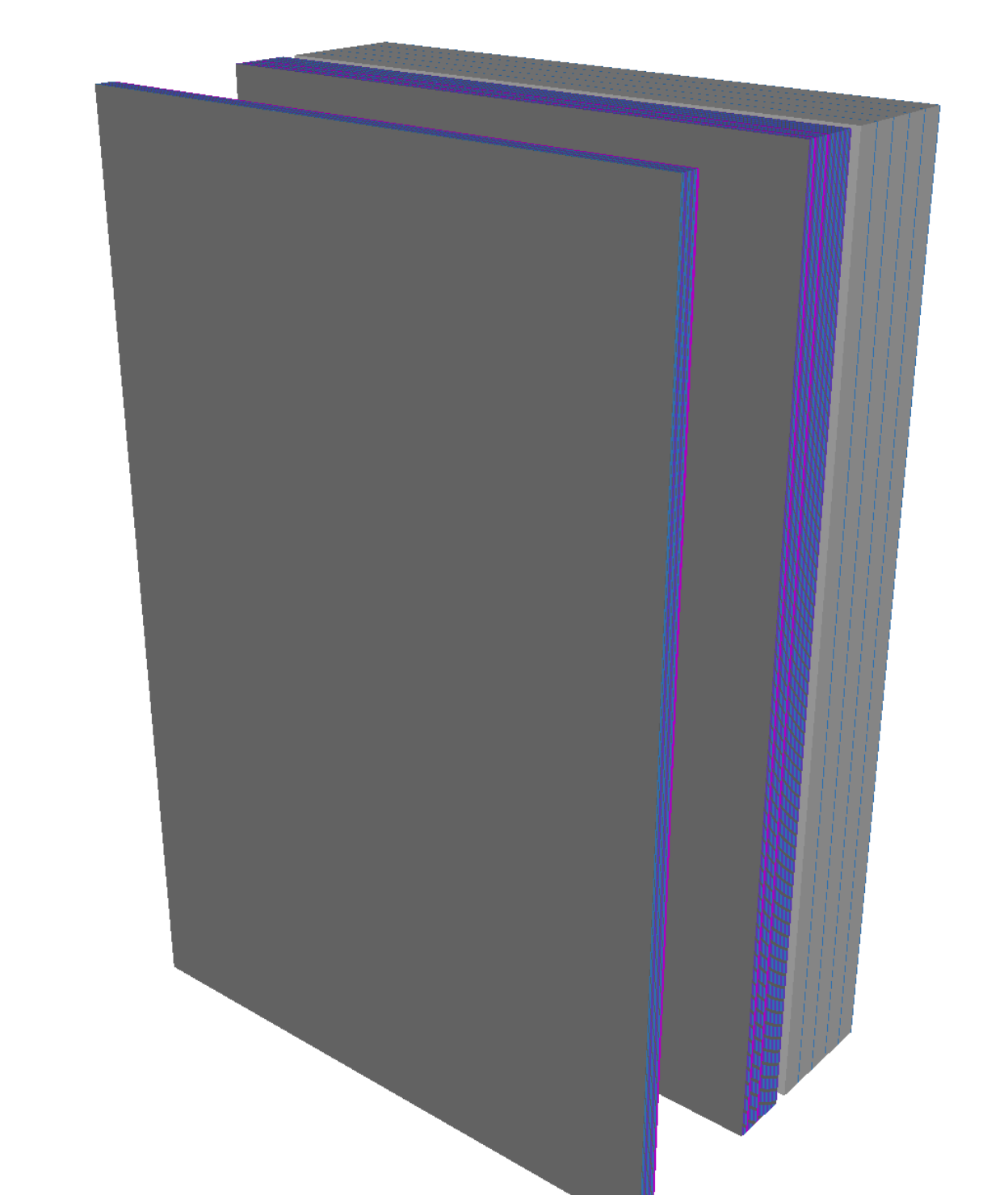}
  \includegraphics[width=0.49\textwidth]{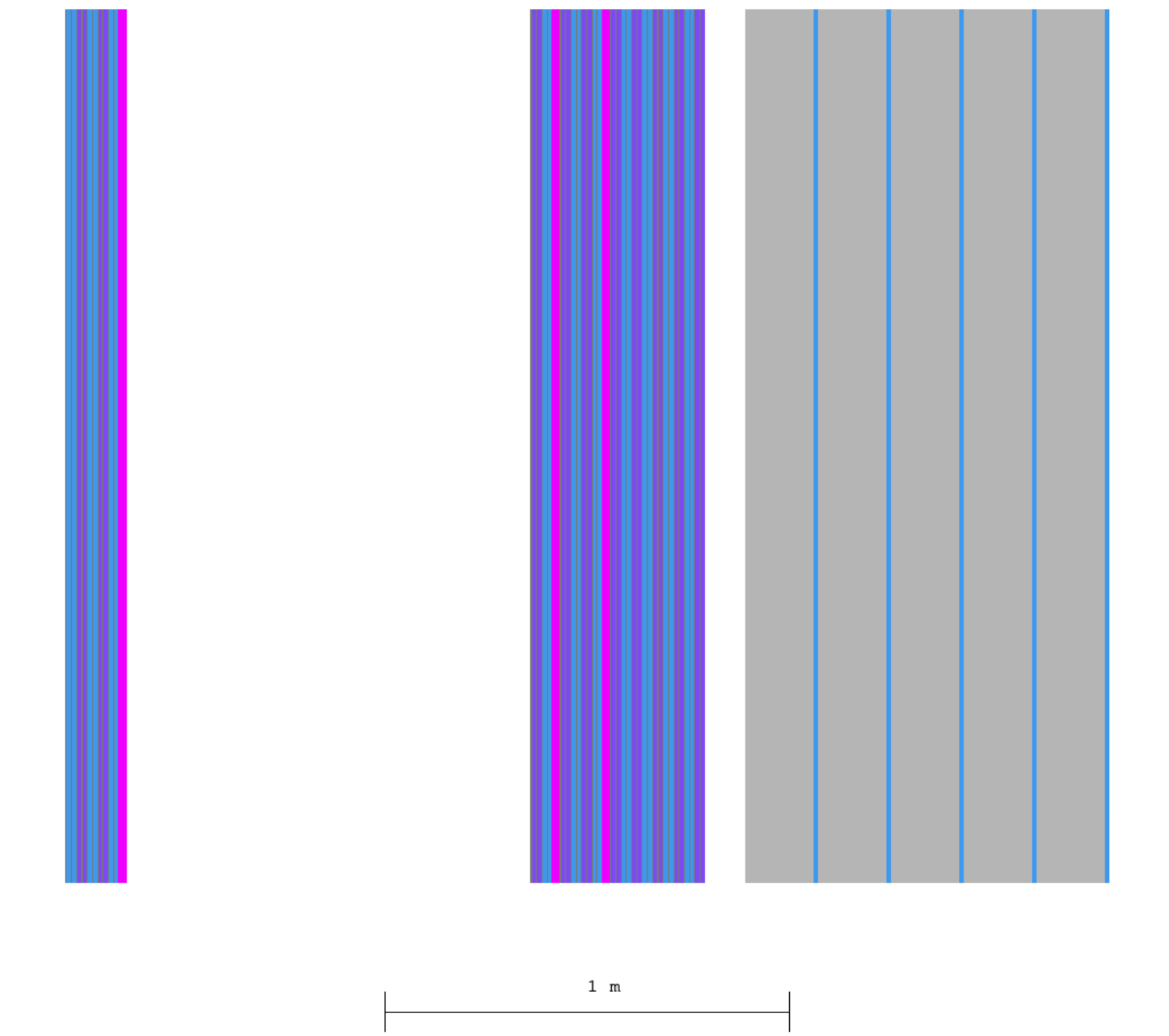}
  \caption{SplitCal in the Geant4 geometry: the six modules in three dimensions (left) and a side view of one module, with $z$ increasing from left to right (right). Each module is 2.16 $\times$ 2.16\,m$^2$. The colours distinguish lead [dark gray], iron [light gray], wide bars [blue], thin bars [purple] and fibre layers [magenta]. The fibre layers are at $z=95.815$, 96.887 and 97.011\,m (H) and 95.825, 96.897 and 97.021\,m (V), and the air gap extends from 95.83 to 96.83\,m. The hadronic section, five iron plates interleaved with wide-bar layers, starts at 97.5\,m and is not used in this study.}
  \label{fig:layout}
\end{figure}

Three detector technologies are used (table~\ref{tab:layers}). Wide bars of 60\,mm pitch measure the energy. Thin bars of 10\,mm pitch and high-precision layers of scintillating fibres also measure the transverse position of the shower. The high-precision layers consist of scintillating fibres of 1.2\,mm diameter in three staggered sublayers, read out at one end by SiPMs of $2.4\times2.4$\,mm$^2$, and are held in aluminium frames. The bars are 2.16\,m long and read out by a SiPM at each end. A 1\,m air gap, starting 0.27\,m behind the front face, divides the calorimeter into an upstream section, which holds two thin-bar layers and one fibre layer per view, and a downstream section with the remaining eight thin-bar and two fibre layers per view (figure~\ref{fig:layout}).

\begin{table}[htbp]
  \centering
  \caption{Active layers of SplitCal, summed over the two views. The wide bars measure the energy; the thin bars and fibre layers also measure the transverse shower position.}
  \label{tab:layers}
 \medskip
  \begin{tabular}{lccc}
    \toprule
    technology & pitch & layers & upstream/downstream of the gap \\
    \midrule
    wide bars    & 60\,mm         & 20 & 6/14 \\
    thin bars    & 10\,mm         & 20 & 4/16 \\
    fibre layers & 2.4\,mm (SiPM) & 6  & 2/4  \\
    \bottomrule
  \end{tabular}
\end{table}

\subsection{Simulation and samples}
\label{sec:samples}

The detector response is simulated with Geant4 11.4.2~\cite{GEANT4:2002zbu,Allison:2006ve,Allison:2016lfl}, with the detector geometry described in GeoModel 6.23.0~\cite{Bandieramonte:2021geomodel}. The FTFP\_BERT reference physics list is used with the standard electromagnetic physics (option~0).

ALP decays are generated with EventCalc~\cite{EventCalc}, which samples the ALP momentum and decay position in the SHiP decay volume ($z=33$--83\,m) from the production tables of SensCalc~\cite{Ovchynnikov:2023cry}. The two photons are the primary particles of the simulation. Six benchmarks are used (table~\ref{tab:samples}); each is generated separately, because the kinematics of the ALPs that decay in the decay volume depend on $\ctau$. At $\ctau=0.01$\,m only energetic ALPs reach the decay volume, and they decay preferentially near its entrance as a result of their shorter lifetime. Each event carries the probability that the ALP decays inside the decay volume; the production spectrum enters through the sampling of the ALP momenta. Results are unweighted unless stated otherwise.

Two particle-gun samples are used: single photons, for the calibration and the single-photon performance, and photon pairs, for the separation of two showers. The single-photon sample contains 40\,000 photons with energies distributed uniformly in $\ln(E)$ between 1 and 150\,GeV. They start from eight points, taken from simulated ALP decay vertices at $z=33.7$--75.9\,m, and are aimed at a point drawn uniformly on the front face, so that they cover every direction with which a photon from these points can enter the calorimeter. The photon-pair sample contains 20\,000 pairs from the same points, with independent energies drawn in the same way and a separation on the front face distributed uniformly in $\ln(d)$ between 10\,mm and 3\,m. The two photons of a pair share a vertex but have no invariant-mass constraint. The Geant4 energy deposits of the two photons are combined into one event before digitisation, so that their light is summed in each readout channel (bar end or fibre SiPM) before saturation, and noise is added once.

\begin{table}[htbp]
  \centering
  \caption{Simulated samples. Each is split into a training (50\%), a validation (25\%) and a test sample (25\%) (section~\ref{sec:protocol}); all results are from the test samples.}
  \label{tab:samples}
  \begin{tabular}{lccc}
    \toprule
    sample & $m$ [GeV] & $\ctau$ [m] & events \\
    \midrule
    ALP & 1.5 & 1    & 38\,296 \\
    ALP & 1   & 1    & 37\,055 \\
    ALP & 1   & 100  & 37\,525 \\
    ALP & 0.5 & 1    & 34\,718 \\
    ALP & 0.5 & 100  & 35\,188 \\
    ALP & 0.5 & 0.01 & 25\,000 \\
    \midrule
    single photons & \multicolumn{2}{c}{1--150\,GeV} & 40\,000 \\
    photon pairs   & \multicolumn{2}{c}{10\,mm--3\,m} & 20\,000 \\
    \bottomrule
  \end{tabular}
\end{table}

\subsection{Readout and SiPM saturation}
\label{sec:readout}

The digitisation assumes the KLauS ASIC~\cite{Yuan:2019lub,Briggl:2018szh,Climescu:2025thesis} and gives one 10-bit ADC value per SiPM, taken from a high-gain or a low-gain channel, with a flag that records which. The energy deposited in a bar or fibre is attenuated towards each end with an attenuation length of 3.5\,m and converted into photoelectrons with the yields of table~\ref{tab:sipm}. The number of photoelectrons fluctuates according to Poisson statistics. Dark counts and optical crosstalk add $k$ further avalanches with probability $0.9\times10^{-k}$, and Gaussian electronics noise of 0.5 photoelectrons is added; together they amount to about 0.6 photoelectrons r.m.s. Only channels with an energy deposit are digitised. The high-gain ADC records one count per photoelectron (three for fibre SiPMs) above a pedestal of 50 counts; above 1000 counts the low-gain channel, with a gain ratio of 28.57, is used. A minimum-ionising particle (MIP) crossing a bar at mid-length yields about 120 photoelectrons per end, as computed from the digitisation constants and consistent with test beam experience.

The saturation of the SiPM pixels is simulated for each readout. Of the $N_\gamma$ photons that reach a SiPM, $n\sim\text{Poisson}(N_\gamma\,\varepsilon)$ are detected, with $\varepsilon$ the photon detection efficiency (PDE). They land on $\Neff=\Npix(1+\delta)$ cells, where $\Npix$ is the number of pixels and $\delta=0.04$ accounts for cells that recover and fire again during the light pulse, as for the CALICE analogue hadron calorimeter~\cite{CALICE:2010fpb}. The signal is the number of distinct cells fired, drawn with the exact mean and variance of the occupancy for the given $n$. Its mean is
\begin{equation}
  \langle n_\text{fired}\rangle=\Neff\left[1-\exp\left(-\frac{N_\gamma\,\varepsilon}{\Neff}\right)\right].
  \label{eq:sat}
\end{equation}
Table~\ref{tab:sipm} gives the pixel counts and the signals at which 5\%, 10\% and 50\% of the light is lost. The wide bars become non-linear smoothly, from photon energies of 1--2\,GeV onwards. The thin bars and the fibre SiPMs, which carry the direction measurement, saturate first. Even with all its cells fired, no SiPM gives more than $\Neff$ photoelectrons.

\begin{table}[htbp]
  \centering
  \caption{SiPM readout. Light yield at the SiPM, pixel count and PDE, and the number of incident photoelectrons $N_\gamma\varepsilon$ at which 5\%, 10\% and 50\% of the light is lost (in brackets: in units of a mid-bar MIP signal). Last column: the signal with all cells fired, $\Neff$. For the fibre SiPMs, the light yield is multiplied by the fraction of the fibre face covered by the SiPM which also enables charge sharing.}
  \label{tab:sipm}
  \small
  \begin{adjustbox}{max width=\textwidth}
  \begin{tabular}{lccccccc}
    \toprule
    readout & PE/MeV & $\Npix$ & PDE & 5\% lost & 10\% lost & 50\% lost & all cells fired \\
    \midrule
    wide-bar end & 79.5 & 14\,331 & 0.5 & 1\,460 (12) & 3\,020 (26) & 22\,800 (195) & 14\,904 \\
    thin-bar end & 79.2 & 2\,668  & 0.4 & 270 (2.3)   & 560 (4.8)   & 4\,250 (36)   & 2\,775 \\
    fibre SiPM   & 300 & 1\,584 & 0.5 & 160 & 330 & 2\,500 & 1\,647 \\
    \bottomrule
  \end{tabular}
  \end{adjustbox}
\end{table}

In the reconstruction, each readout is desaturated before the two ends of a bar are combined:
\begin{equation}
  n_\text{PE}=-\Neff\,\ln\left(1-\frac{n_\text{fired}}{\Neff}\right),
  \label{eq:desat}
\end{equation}
with the occupancy $n_\text{fired}/\Neff$ capped at 0.99. $\Neff$ is taken from the digitisation, so the correction assumes a perfectly known response; section~\ref{sec:neff} tests this assumption. On the digitisation model, eq.~\eqref{eq:desat} recovers the mean number of photoelectrons to 0.2\% up to four times the pixel count, at the cost of an additional spread per readout of up to 3.5\% for thin bars and 4.7\% for fibre SiPMs at the highest occupancies. Above 99\% occupancy, however, one low-gain ADC count corresponds to about 1\% of $\Neff$, and light beyond about $4.6\,\Neff$ per readout is lost: in the cores of photons above about 20\,GeV the thin-bar SiPMs saturate irreversibly. Sections~\ref{sec:energy} and~\ref{sec:direction} quantify the consequences.

Three readouts are compared:
\begin{itemize}
  \item \emph{desaturated} (default): pixel saturation is simulated and corrected with eq.~\eqref{eq:desat}; all results are for this readout unless stated otherwise;
  \item \emph{without saturation}: no pixel saturation and no low-gain ADC limit, an ideal reference;
  \item \emph{uncorrected}: pixel saturation is simulated but not corrected.
\end{itemize}
With the exception of the pixel occupancy, the three use the same random-number sequence, so they agree channel by channel far below saturation and can be compared event by event. The digitisation does not include the charge per photoelectron and its spread, channel-to-channel gain variations, or timing.

\section{Reconstruction}
\label{sec:reco}

\subsection{Hits}

ADC values are converted into photoelectrons, desaturated, and expressed in units of a nominal MIP signal. The signals $L$ and $R$ at the two ends of a bar are combined as the geometric mean $\sqrt{LR}$, which does not depend on the position along the bar for an exponential attenuation. Hits below 0.1\,MIP are discarded. Each hit carries its energy and only its measured coordinate: $y$ in H layers and $x$ in V layers. For shower finding, adjacent fired fibre SiPMs are merged into one hit; for the direction fit (section~\ref{sec:dirfit}) every SiPM is used individually.

\subsection{Shower profiles in each view}
\label{sec:linefit}

In each view, a shower appears as a shower profile, found independently of the other view. It is modelled as a straight line $u(z)=u_0+s\,(z-z_\text{ref})$, with $u=y$ or $x$, where $u_0$ is the intercept at a reference plane $z_\text{ref}=97.0$\,m, close to the downstream fibre layers, and $s$ is the slope. Its transverse shape is a Gaussian core plus a Laplace halo, $(1-h)\,G(u;\sigma_\text{c})+h\,L(u;\lambda_\text{h})$, integrated over each bar or SiPM, with parameters for each technology on each side of the gap. Two-component lateral shapes of this kind are standard for electromagnetic showers~\cite{Grindhammer:1993kw}; the Laplace halo is an empirical choice. Each shower profile carries a free fraction of the energy in each layer, so no longitudinal shape is imposed, and a flat noise term is included in every layer. Line parameters and energy fractions are fitted by maximum likelihood. Since a hit can receive energy from several showers, the fit alternates between two steps: each hit's energy is shared among the shower profiles in proportion to their predicted contributions, and each profile is refitted to its share. This is the expectation--maximisation algorithm~\cite{Dempster:1977}. The shape parameters were measured on photons of the training sample of the $m=1$\,GeV, $\ctau=1$\,m benchmark (section~\ref{sec:protocol}).

Shower profiles are added iteratively. A Hough transform~\cite{Hough:1962} of the hits that the current profiles do not explain proposes candidate lines with $|s|\le0.08$, and the candidates with the largest summed energy along the line are tried in turn. A candidate is kept if, after a refit, it has at least 30\,MIP, its most energetic layer at least 8\,MIP, it crosses no other profile, and its significance is $Z\ge20$. $Z$ is the energy observed in a narrow window around the candidate line in excess of what the other showers, with their lines fixed, and the noise predict there, after subtracting any unexplained excess in the adjacent sidebands. It is combined over the layers with a matched filter and divided by its uncertainty, which includes a model term of 50\% of the predicted energy, correlated across layers, so that a mismodelled profile does not average away. A backward pass then merges duplicate lines; lines closer than one core width in a layer that carries energy; and pairs of lines within 50\,mm at the gap whose upstream fractions are complementary, i.e.\ one shower split by the gap. It then removes the weakest profiles below the thresholds. Soft photons are recovered by lowering the threshold to $Z\ge10$ for isolated profiles, with no more energetic profile within 200\,mm. The photon they form is then required to look alike in both views (a significance ratio of at most 3.7 and depths within 280\,mm); otherwise the view is refitted with $Z\ge20$. Compared with the same reconstruction without this recovery, the efficiency for photons below 5\,GeV rose from 49\% to 88\% in the validation sample, with 0.07 percentage points more events with an extra photon.

The slope range $|s|\le0.08$ excludes about 1\% of the ALP photons, which are soft, with a median energy of 2.8\,GeV. Widening the range to 0.25 lost photons with small slopes and let 60--80\% more fake profiles through. A hard shower produces many Hough peaks at nearby intercepts and slopes; with the wider range, these filled the list of eleven candidates tried at each step, and the search stopped before it reached the lines of softer photons.

\subsection{Combining the two views}
\label{sec:assembly}

In each view, shower profiles whose intercepts at $z_\text{ref}$ lie within 125\,mm are joined into groups. The groups of the two views are then paired into photons. The view with fewer groups supplies the centres, and every group of the other view is attached to one centre. The assignment minimises a $\chi^2$ of two terms. The first is the energy asymmetry $\delta=(E_\text{c}-\sum E_\text{l})/(E_\text{c}+\sum E_\text{l})$ between a centre and its attached groups, with resolution $\sqrt{0.10^2/E+0.01^2}$. The second is the difference of the shower depths in the two views, $z_\text{H}-z_\text{V}-(60-7\ln E)$\,mm, with resolution $\sqrt{(95\,\text{mm})^2/E+(12\,\text{mm})^2}$; $E$ is the photon energy in GeV. These resolutions and the depth offset describe the cross-view energy agreement and the depth offset measured on isolated single photons of the training and validation samples. The number of photons is the larger of the two group counts; no multiplicity is assumed. A group attached to several photons is shared in proportion to their energies in the other view.

\subsection{Photon directions and the decay vertex}
\label{sec:dirfit}

Events with exactly two photons are vertexed. Events with fewer photons (1.0--5.2\% of the ALP events with both photons in acceptance) or more (0.6\%) are counted as failures (section~\ref{sec:pairs}). The direction of each photon in each view is refitted from its thin-bar and fibre hits; the wide bars are not used. In each layer, the transverse position is the maximum-likelihood fit of a two-component GFLASH radial profile~\cite{Grindhammer:1993kw}, integrated over the bars or SiPMs, at the shower age of that layer. The shower age follows from a longitudinal gamma profile fitted to the layer energies, with the depth of the first conversion as a free parameter. A line through the layer positions, weighted by layer dispersions estimated in situ, gives the direction. Each projection needs at least five thin-bar or fibre hits. If both photons share a group that holds one shower profile in a view, that view gives a single line: it fixes the transverse vertex coordinate, and $z$ comes from the other view. If the shared group holds several profiles, they are assigned to the photons with the $\chi^2$ of section~\ref{sec:assembly}.

The common vertex is found by a scan in $z$, from $-20$ to 95.5\,m in steps of 250\,mm, followed by a golden-section refinement around the minimum. At each trial $z$, each view fits the layer positions of both photons with lines through one common transverse point, with a free slope per photon; $\chi^2(z)$ is the sum over the two views. The vertex $x$ comes from the V view and $y$ from the H view. Neither the decay volume nor the target position is used as a constraint, and a minimum at the edge of the scan counts as a failure. The uncertainty on a single vertex $\sigma_z$ is half the $\Delta\chi^2=1$ interval. For it to describe the spread of the vertices, the layer uncertainties are scaled by a factor $K=5.19$, determined from the vertex pulls of the training sample; without it, $\sigma_z$ is about five times too small.

\subsection{Energy and invariant mass}
\label{sec:energycal}

The photon energy is $E=\sum_c w_c\,M_c+E_0$, where $M_c$ is the summed MIP signal of the photon's hits of technology $c$ (wide, thin, fibre) on one side of the gap, $w_c$ are six weights and $E_0$ an offset. They are fitted on the training sample of the single photons above 1\,GeV, excluding photons within 150\,mm of the outer edge. Because the thin bars' SiPMs saturate irreversibly at high energy (section~\ref{sec:readout}), a response curve $\langle E/E_\text{true}\rangle(E_\text{true})$ is then measured on the same photons and inverted. Each readout is calibrated in the same way. The invariant mass is $m=\sqrt{2E_1E_2(1-\cos\theta)}$, where $\theta$ is the angle between the directions from the fitted vertex to the shower positions of the two photons.

\subsection{Training, validation and test samples}
\label{sec:protocol}

Every sample is split by a fixed function of the event number into a training (50\%), a validation (25\%) and a test sample (25\%); the split is made per event, so both photons of an event are in the same sample. The calibrations (the transverse shape of section~\ref{sec:linefit}, the energy weights and response curve, and the error scale $K$) are derived on the training samples, and every choice of method was made on the validation samples. All results are from a single evaluation of the test samples, which agree with the validation samples within their statistical uncertainties.

The residual distributions of the vertex and of the mass have non-Gaussian tails, so their widths are quoted with the fraction of entries in the tails. The resolution of the vertex position is taken as $\text{RMS}_{90}$ which eliminates excessive outliers coming in particular from photons in the corners of the detector. The r.m.s.\ about their mean of the 90\% of the residuals closest to the median is used; for a Gaussian, $\text{RMS}_{90}=0.789\,\sigma$, and 1.4\% of the entries lie beyond $3\,\text{RMS}_{90}$. The vertex bias is the median residual. The mass resolution is the standard deviation $\sigma$ of a Gaussian fitted to the core of the distribution, within $\mu\pm2\sigma$, quoted with the fraction beyond $\mu\pm3\sigma$, which would be 0.27\% for a Gaussian. The vertex and mass widths are therefore different quantities. Other widths are half the central 68\% interval (16th to 84th percentile), which equals $\sigma$ for a Gaussian but does not depend on the tails. The mass resolution is $\sigma(m)/m_\text{true}$, and the mass bias is $\text{median}(m)/m_\text{true}-1$. Uncertainties on fractions are binomial. Ratios between two readouts are computed on the same events, so their uncertainties are obtained by resampling the events (bootstrap), which accounts for the correlation between the readouts.

\section{Single photons}
\label{sec:single}

\subsection{Photon finding}

A photon counts as found if a reconstructed photon cluster lies within 150\,mm of the extrapolated true photon direction in both views. Of the 10\,000 test photons, 95.7\% are found: 89\% below 5\,GeV and 99\% above. Photons steeper than the slope range in one view are still found in 93\% of the cases, with a shallower line. An extra photon appears in 1.5\% of the events when a shower is split in two, or a fake, i.e.\ a photon built from shower fluctuations or noise.

Compared with the readout without saturation, the desaturated readout finds 0.1 percentage points fewer photons. The loss is concentrated at 1--2\,GeV, where it reaches 1.3 points (training and validation samples) and where a candidate line falls below the significance threshold in one view. The hit energies agree within 0.1\%; the most likely cause is the occupancy of whole cells near threshold, where two photoelectrons in one cell move a hit by one cell or switch it on or off. Without desaturation, 8.6\% of the photons at 1--2\,GeV would be lost.

\subsection{Energy}
\label{sec:energy}

\begin{figure}[htbp]
  \centering
  \includegraphics[width=0.6\textwidth]{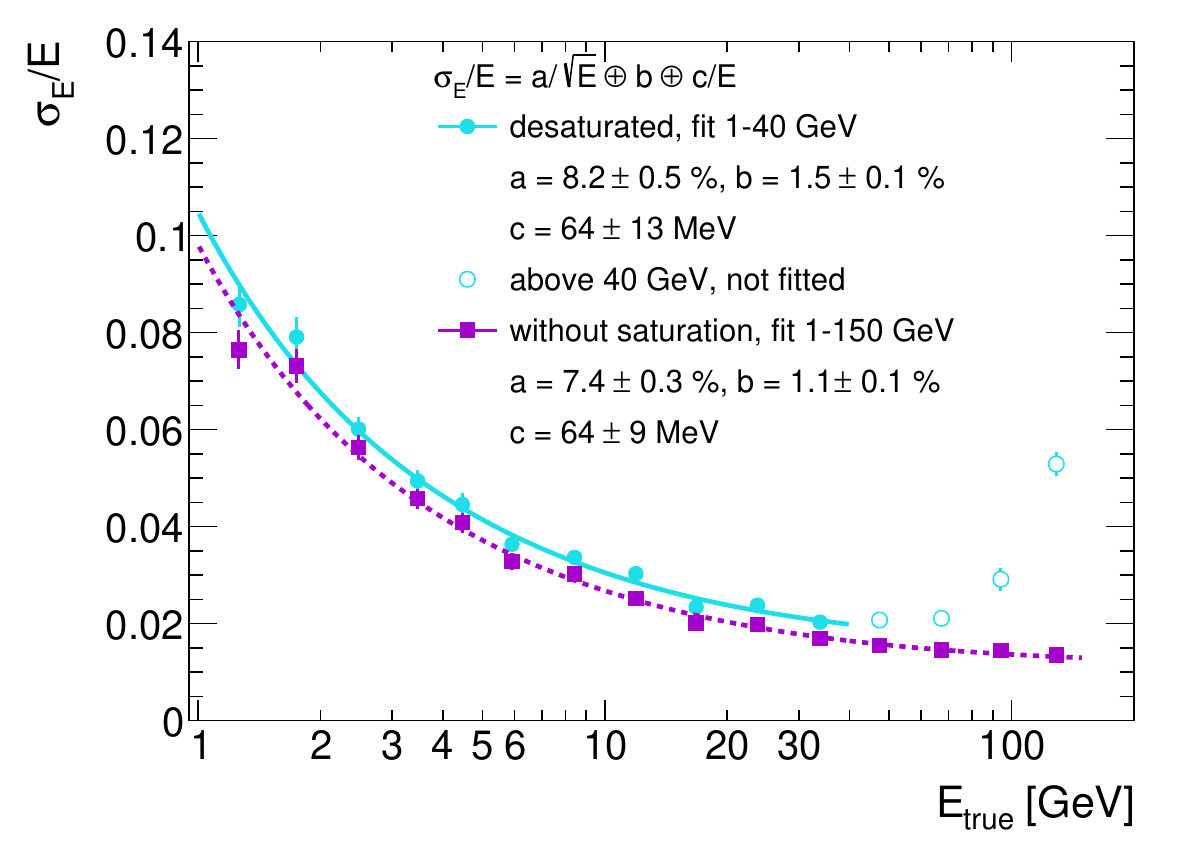}
  \caption{Single photons: energy resolution as a function of the true energy, for the desaturated readout and the readout without saturation, with the fits of $a/\sqrt{E}\oplus b\oplus c/E$ described in the text (desaturated up to 40\,GeV, without saturation up to 150\,GeV). Open points: desaturated readout above 40\,GeV, not fitted.}
  \label{fig:energy}
\end{figure}

After calibration, the response of ALP photons is within 0.5\% of unity from 1 to 150\,GeV (table~\ref{tab:response}, figure~\ref{fig:energy}). Up to 40\,GeV, the energy resolution of single photons is described by $\sigma_E/E=a/\sqrt{E}\oplus b\oplus c/E$, with $a=8.2\pm0.6\%\sqrt{\text{GeV}}$, $b=1.50\pm0.18\%$ and $c=64\pm18$\,MeV ($\chi^2/\text{ndf}=13.9/8$; uncertainties scaled by $\sqrt{\chi^2/\text{ndf}}$). Without saturation the same form describes the resolution up to 150\,GeV, with $a=7.4\pm0.3\%\sqrt{\text{GeV}}$, $b=1.15\pm0.06\%$ and $c=64\pm10$\,MeV ($\chi^2/\text{ndf}=14.1/12$). The noise term was included because it is significant for both readouts on the validation samples. It comes from the reconstruction, not from the readout: the Geant4 visible energy, fitted in the same way, has none, and the electronics noise amounts to about 1\,MeV. The parameters $a$ and $c$ are strongly anti-correlated ($-0.8$ to $-0.9$), so $a$ alone should not be compared with fits without a noise term. Fitted in the same way, the reconstructed energy has a sampling term 1.10 times that of the Geant4 visible energy (validation sample). Above about 40\,GeV the width of the desaturated readout no longer follows this form and is shown point by point in figure~\ref{fig:energy}: $2.1\%$ at 47 and 67\,GeV, $2.9\%$ at 94\,GeV and $5.3\%$ at 129\,GeV, against 1.3\% for the visible-energy fluctuations of the sampling structure in Geant4. Photons above 150\,GeV are measured 11\% low with a width of 9\%. Both effects come from the saturation of the thin-bar SiPMs. Without desaturation, no linear calibration recovers the response: the width is 7--15\% at all energies.

\begin{table}[htbp]
  \centering
  \caption{Response of ALP photons: deviation of the median of $E/E_\text{true}$ from unity and relative width $\sigma/\text{median}$, in \%, for the three readouts (all benchmarks combined).}
  \label{tab:response}
  \begin{tabular}{lcccccc}
    \toprule
    & \multicolumn{2}{c}{desaturated} & \multicolumn{2}{c}{without saturation} & \multicolumn{2}{c}{uncorrected} \\
    $E_\text{true}$ [GeV] & response & width & response & width & response & width \\
    \midrule
    1--5     & $-0.5$  & 6.3 & $-0.8$ & 5.8 & $+0.3$  & 12 \\
    5--10    & $0.0$   & 4.5 & $-0.1$ & 4.0 & $+0.1$  & 10 \\
    10--20   & $+0.3$  & 3.2 & $+0.1$ & 2.8 & $+0.7$  & 8.7 \\
    20--40   & $+0.5$  & 2.7 & $+0.3$ & 2.1 & $+1.1$  & 7.5 \\
    40--70   & $+0.5$  & 2.6 & $+0.3$ & 1.8 & $+0.6$  & 8.2 \\
    70--150  & $+0.5$  & 3.7 & $+0.4$ & 1.6 & $+0.2$  & 12 \\
    150--400 & $-10.7$ & 9.0 & $+0.2$ & 1.6 & $-16.0$ & 15 \\
    \bottomrule
  \end{tabular}
\end{table}

\subsection{Direction}
\label{sec:direction}

\begin{figure}[htbp]
  \centering
  \includegraphics[width=0.6\textwidth]{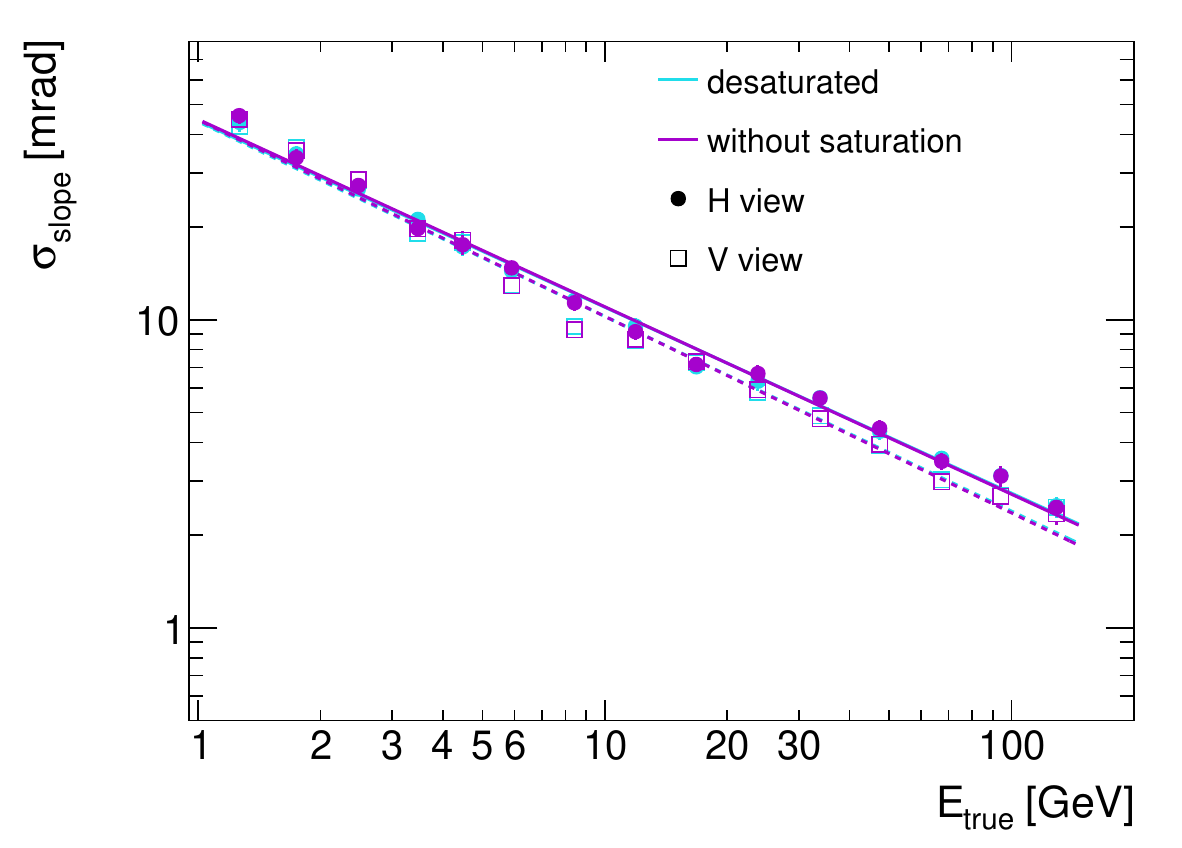}
  \caption{Slope resolution of single photons after shower finding as a function of the true energy, in the H and V views, for the desaturated readout and the readout without saturation, with the power-law fits described in the text.}
  \label{fig:slope}
\end{figure}

The slope resolution of single photons at the shower-finding stage follows $s_{10}\,(E/10\,\text{GeV})^{-p}$, with $s_{10}=10.99\pm0.17\mrad$, $p=0.604\pm0.011$ in the H view and $s_{10}=10.26\pm0.14\mrad$, $p=0.632\pm0.010$ in the V view (figure~\ref{fig:slope}), the same within the uncertainties as without saturation ($11.03\pm0.17\mrad$, $p=0.608\pm0.012$ in H; $10.26\pm0.14\mrad$, $p=0.638\pm0.011$ in V). For isolated ALP photons, the direction fit of section~\ref{sec:dirfit}, which is used for the vertex, has a resolution of $6.17\mrad\,(E/10\,\text{GeV})^{-0.81}$, against $6.25\mrad\,(E/10\,\text{GeV})^{-0.84}$ without saturation and $6.12\mrad\,(E/10\,\text{GeV})^{-0.68}$ uncorrected.

Saturation degrades the direction of hard photons (table~\ref{tab:hardslope}). Without correction, the slope resolution is worse by 30--90\% above 57\,GeV. Desaturation removes most of this loss and leaves 9--13\% above about 80\,GeV, again from the irreversible saturation of the thin-bar SiPMs.

\begin{table}[htbp]
  \centering
  \caption{Slope resolution of ALP photons relative to the readout without saturation, in bins of the true photon energy (validation sample).}
  \label{tab:hardslope}
  \begin{tabular}{lccccc}
    \toprule
    $E_\text{true}$ [GeV] & 3--57 & 57--79 & 79--111 & 111--156 & 156--218 \\
    \midrule
    desaturated / without saturation & 0.99--1.02 & 1.01 & 1.09 & 1.13 & 1.11 \\
    uncorrected / without saturation & 0.98--1.21 & 1.31 & 1.42 & 1.58 & 1.87 \\
    \bottomrule
  \end{tabular}
\end{table}

\section{Photon pairs}
\label{sec:pairs}

In ALP events with both photons in acceptance, the correct number of photons is found in 94.2--98.4\% of the events. One photon is missing in 1.0--5.2\%, most often at $m=0.5$\,GeV, where the softer photon frequently has only a few GeV, and an extra photon appears in 0.56--0.65\%.

\begin{figure}[htbp]
  \centering
  \includegraphics[width=0.6\textwidth]{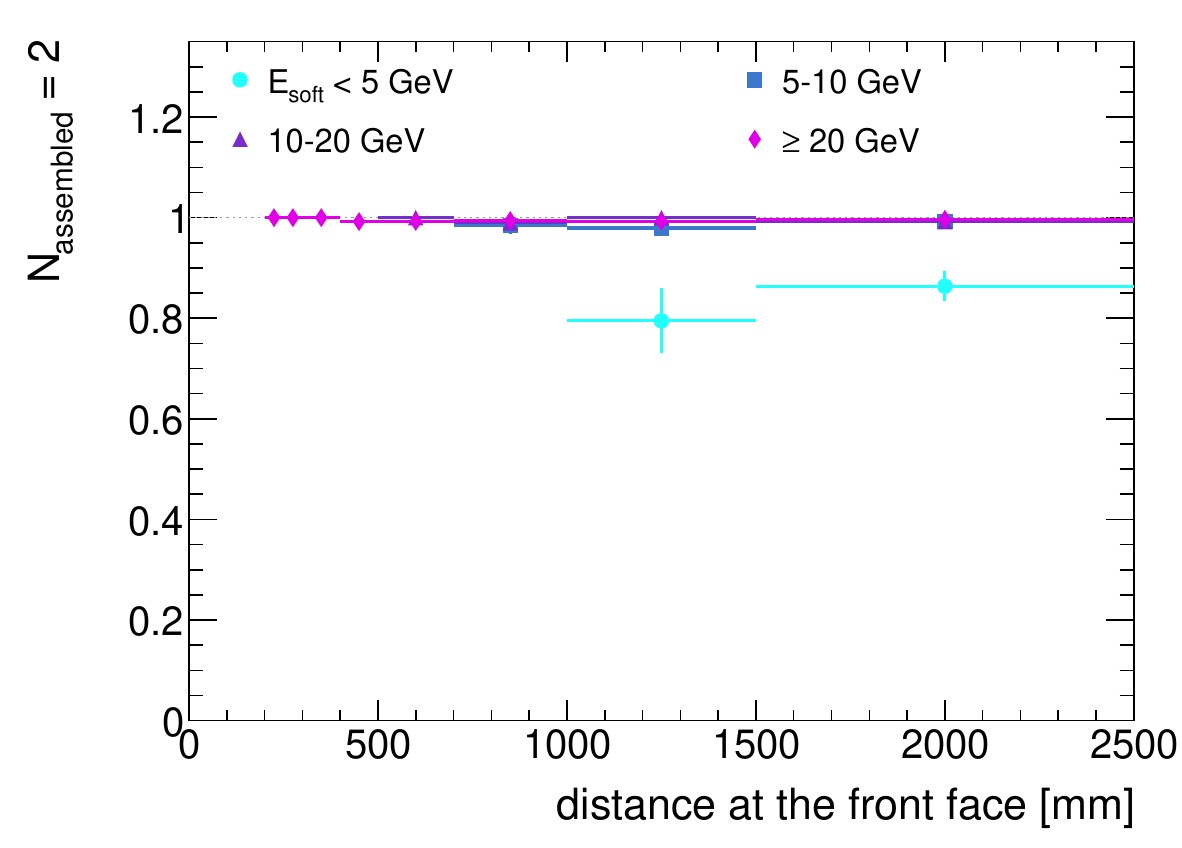}
  \caption{Fraction of events with exactly two reconstructed photons as a function of the distance between the two photons on the front face, in classes of the true energy of the softer photon, for $m=1$\,GeV, $\ctau=1$\,m.}
  \label{fig:pairs}
\end{figure}

The separation of two photons is limited by the shower width. In the particle gun pairs, below about 80\,mm the line fit describes both showers as one, and between 80 and 125\,mm the grouping of section~\ref{sec:assembly} merges them, so no pair closer than 125\,mm is resolved. In the ALP samples such pairs are rare: fewer than 2\% of the pairs are closer than 200\,mm. Between 250\,mm and 1\,m exactly two photons are reconstructed in 89--100\% of the events, and at 1.5--2.5\,m in 91--98\% (figure~\ref{fig:pairs}). The exception is $\ctau=0.01$\,m at large separation (25\%), where a photon of a few GeV accompanies one of about 100\,GeV. A soft photon is also harder to find next to a hard one. In the photon pairs, a photon below 5\,GeV is found in a given view in 63\% of the cases when the other photon is harder, against 87\% for an isolated photon. Most of this loss happens in the candidate search: the hard shower produces many Hough peaks near its own line, which are tried first and use up the candidates of that step. A larger search recovered part of this loss but added as many extra photons in the ALP samples, and absorbing nearby fragments would have recovered two thirds of the pairs at 80--125\,mm at the cost of 70\% more extra photons; neither was adopted.

\section{Decay vertex and invariant mass}
\label{sec:vertex}

\subsection{Performance per benchmark}

\begin{figure}[htbp]
  \centering
  \includegraphics[width=0.48\textwidth]{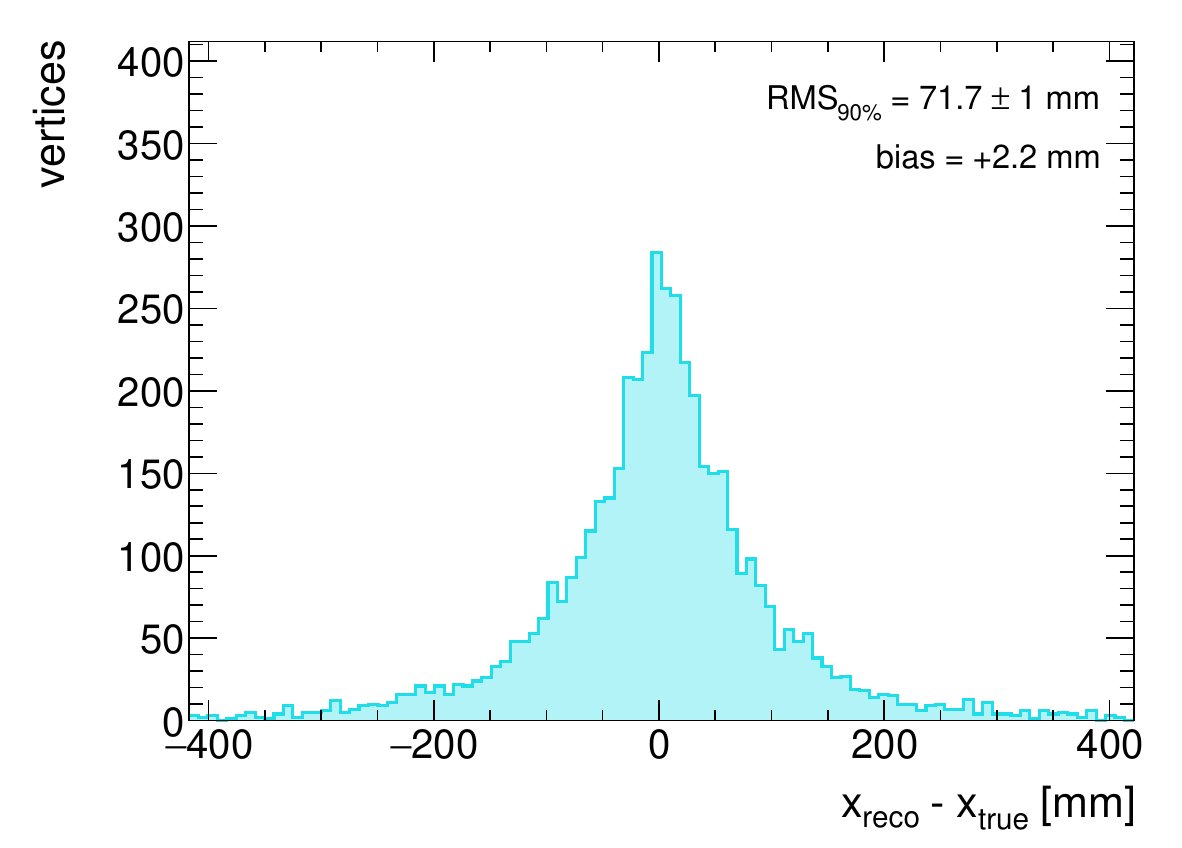}\hfill
  \includegraphics[width=0.48\textwidth]{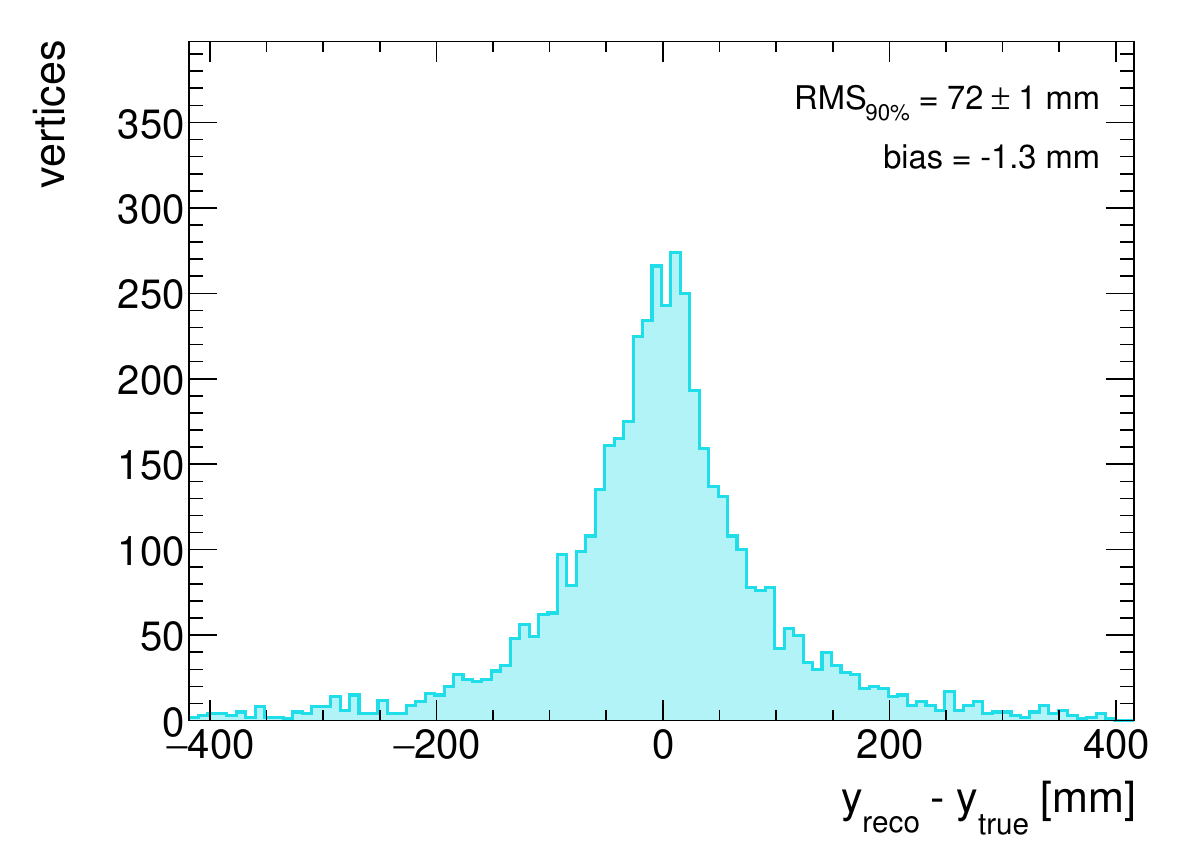}\\[2ex]
  \includegraphics[width=0.48\textwidth]{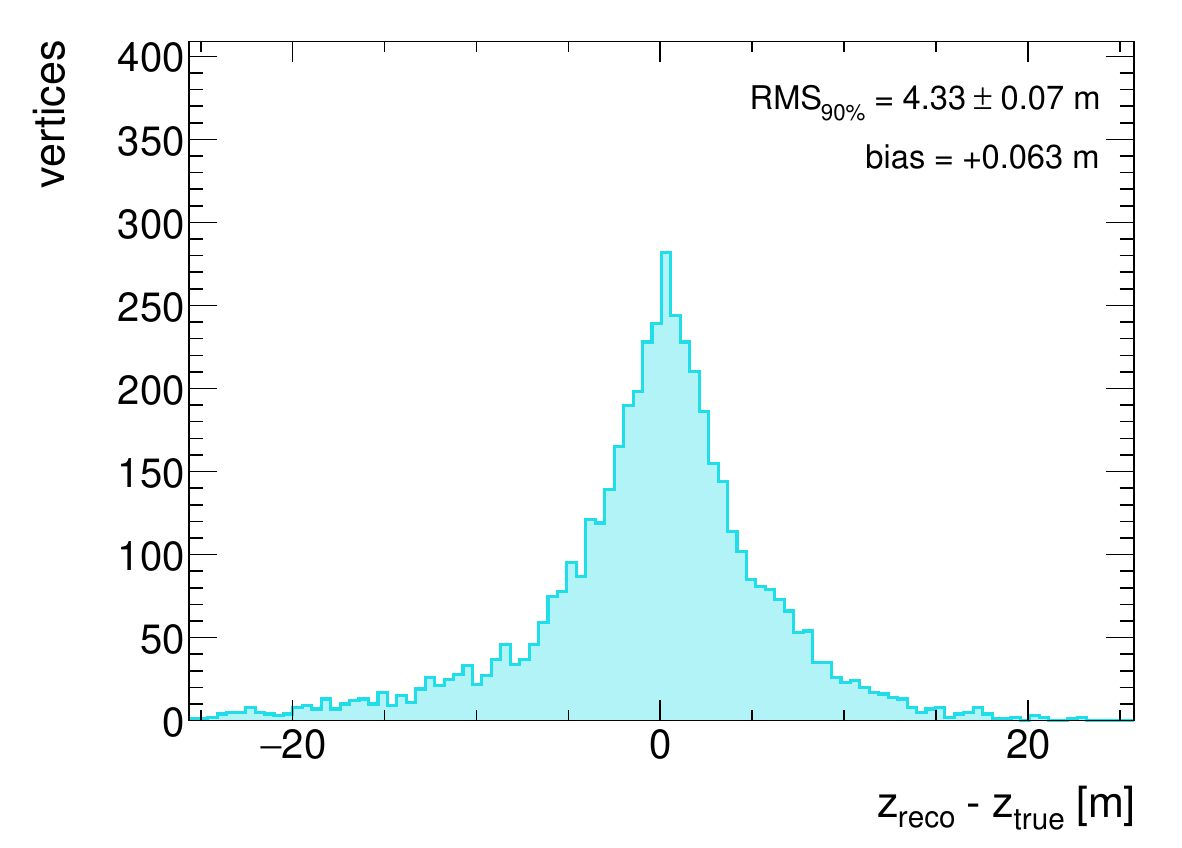}\hfill
  \includegraphics[width=0.48\textwidth]{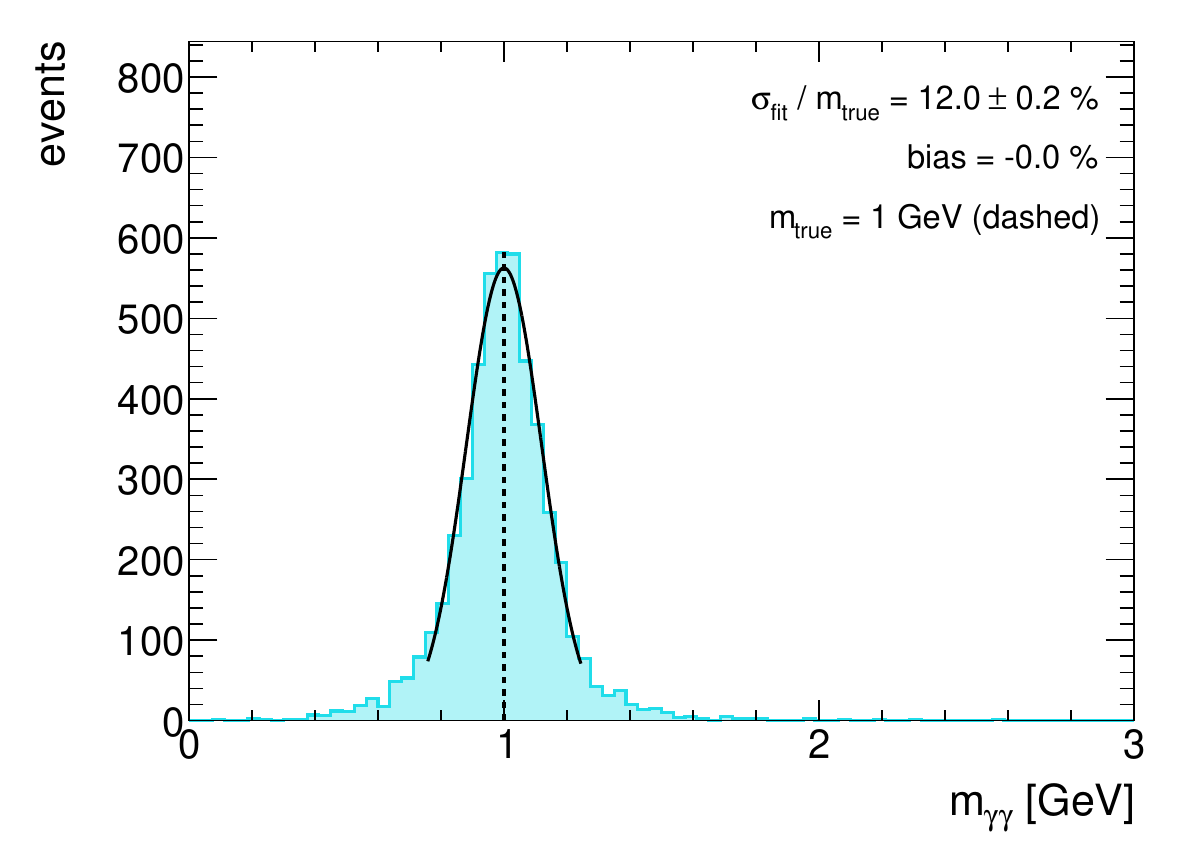}
  \caption{Residuals of the vertex position in $x$ (top left), $y$ (top right) and along the beam (bottom left), with their $\text{RMS}_{90}$ and median, and the reconstructed invariant mass with the Gaussian fit to its core (bottom right), for $m=1$\,GeV, $\ctau=1$\,m.}
  \label{fig:vtxmass}
\end{figure}

A vertex is found in nearly every event in which both photons cross the front face and the back plane of the calorimeter: 90--99\% of them at 0.5--1.5\,GeV and 83\% at $\ctau=0.01$\,m (table~\ref{tab:vertex}). Relative to all events with both photons in acceptance, this is 81--97\% (table~\ref{tab:effchain}). The precision is set by the photon directions and falls with the opening angle. Along the beam the resolution goes from 2.9\,m at 1.5\,GeV to 7--8\,m at 0.5\,GeV, transversely from 5.5 to 11--12\,cm, and the mass resolution from 8.5\% to 22\% (figure~\ref{fig:vtxmass}). The transverse resolution is the same in $x$, measured by the V view, and in $y$, measured by the H view, within 7\%. At $\ctau=0.01$\,m, where energetic ALPs decay far upstream, the longitudinal resolution is 13\,m and the mass resolution 26\%. The distributions have tails: 6.6--9.3\% of the vertices lie beyond $3\,\text{RMS}_{90}$ from the mean (2.6\% in $z$ at $\ctau=0.01$\,m), against 1.4\% for a Gaussian, and 3--5\% of the masses beyond $3\sigma$.

The mass is limited by the angle, not by the energies. With the true opening angle, the measured energies alone give a mass resolution of 2--3\%. With the true energies, the measured angle gives 93--101\% of the full resolution. This is in accordance to previous work \cite{Climescu:2025thesis}. At $\ctau=0.01$\,m the median opening angle is only 9\,mrad, and the angle measurement shifts the vertex downstream by 2.5\,m and the mass up by 3\%.

\begin{table}[htbp]
  \centering
  \caption{Vertex and mass per benchmark. Good vertex: fraction of the events with both photons crossing the front face and the back plane of the calorimeter. Vertex resolutions: $\text{RMS}_{90}$ of the residuals; $\Delta z$: reconstructed minus true $z$. Mass resolution: width of a Gaussian fit to the core. Statistical uncertainties: 0.2--0.5\% on the fractions, 0.9--2.6\,mm on the transverse and 0.04--0.15\,m on the longitudinal resolution, 0.1--0.4\% on $\smm$.}
  \label{tab:vertex}
  \begin{tabular}{cccccccc}
    \toprule
    $m$ [GeV], $\ctau$ [m] & good vertex & $x$ [mm] & $y$ [mm] & $z$ [m] & median $\Delta z$ [m] & $\smm$ & mass bias \\
    \midrule
    1.5, 1    & 98.5\% & 55.7  & 54.1  & 2.94  & $-0.08$ & 8.5\%  & $-0.6\%$ \\
    1, 1      & 97.3\% & 71.7  & 72.0  & 4.33  & $+0.06$ & 12.0\% & $0.0\%$ \\
    1, 100    & 97.1\% & 67.0  & 68.1  & 3.90  & $-0.07$ & 12.0\% & $-0.3\%$ \\
    0.5, 1    & 90.4\% & 113.2 & 119.4 & 7.93  & $+0.30$ & 22.4\% & $+0.9\%$ \\
    0.5, 100  & 90.3\% & 109.1 & 110.1 & 6.98  & $+0.23$ & 22.0\% & $+0.7\%$ \\
    0.5, 0.01 & 82.9\% & 67.5  & 63.4  & 12.95 & $+2.48$ & 25.9\% & $+2.9\%$ \\
    \bottomrule
  \end{tabular}
\end{table}

\subsection{A single resolution curve}
\label{sec:rcurve}

\begin{figure}[htbp]
  \centering
  \includegraphics[width=0.48\textwidth]{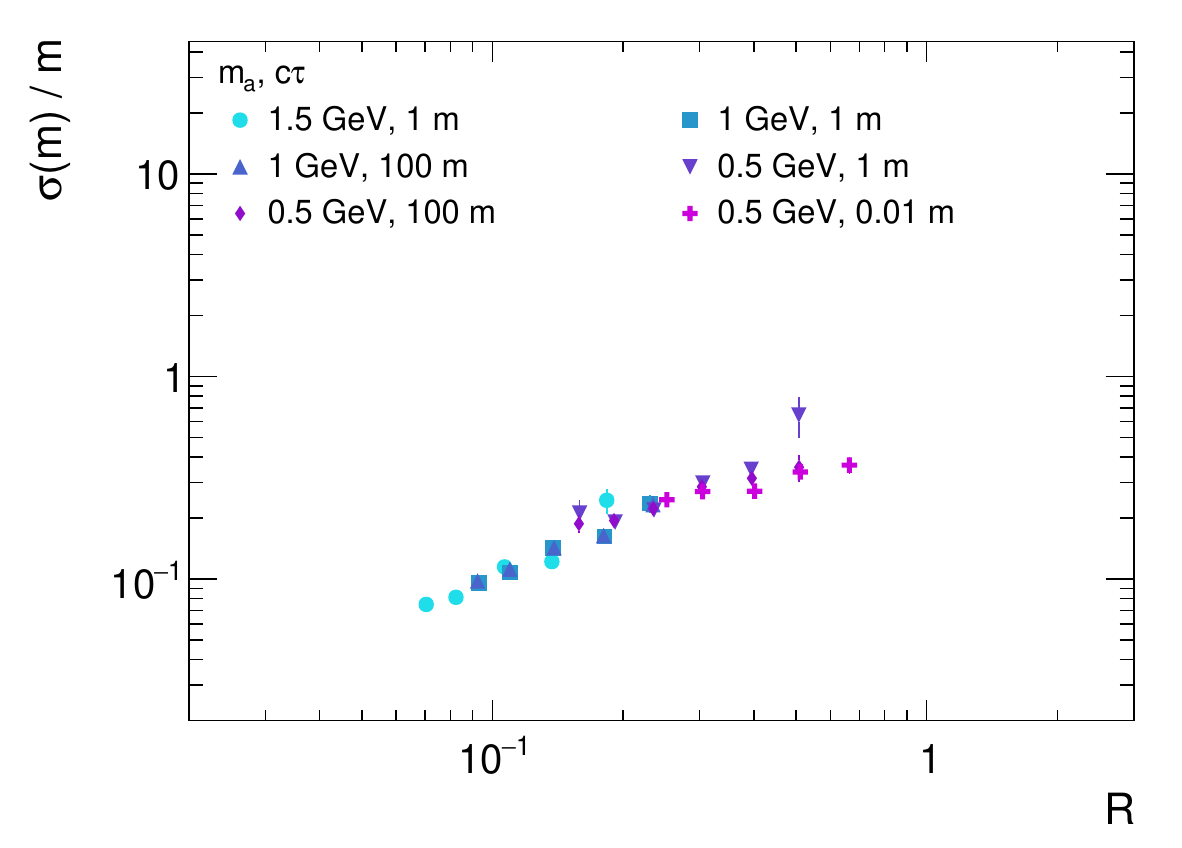}\hfill
  \includegraphics[width=0.48\textwidth]{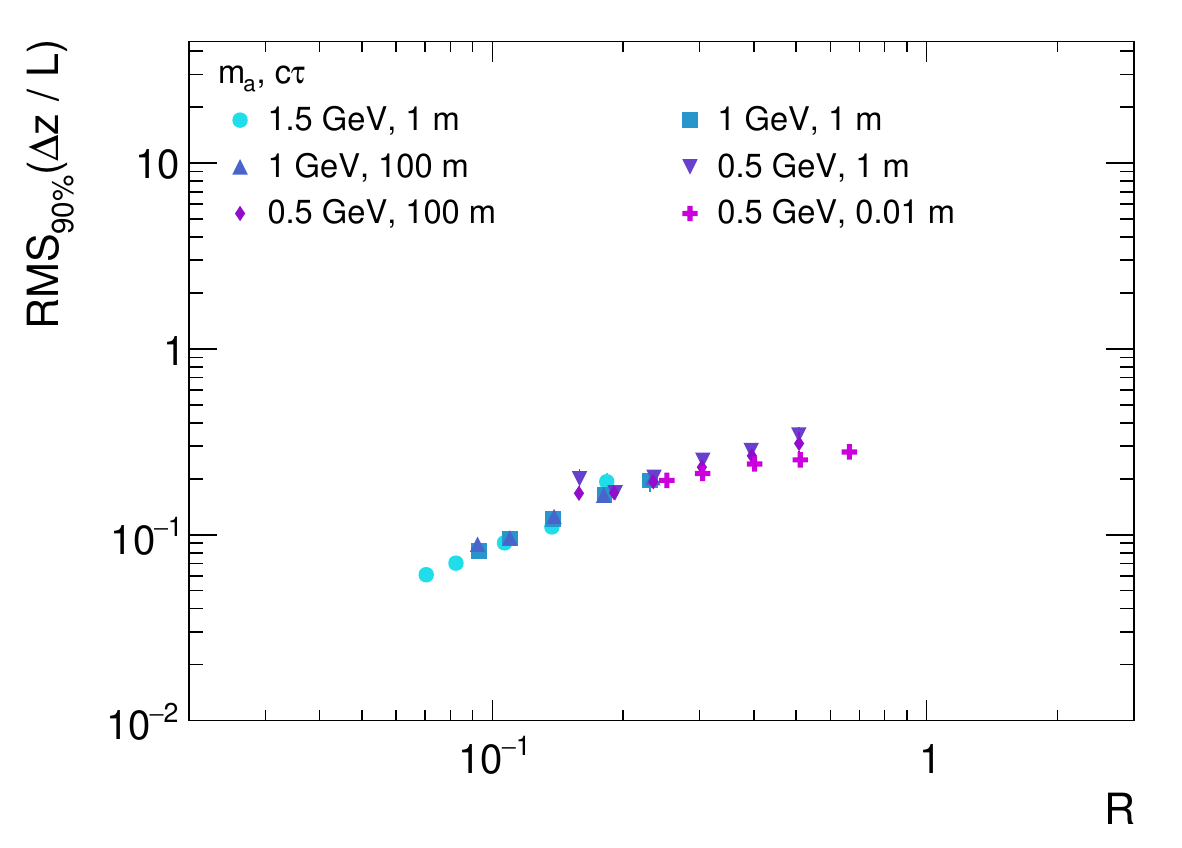}\\[2ex]
  \includegraphics[width=0.48\textwidth]{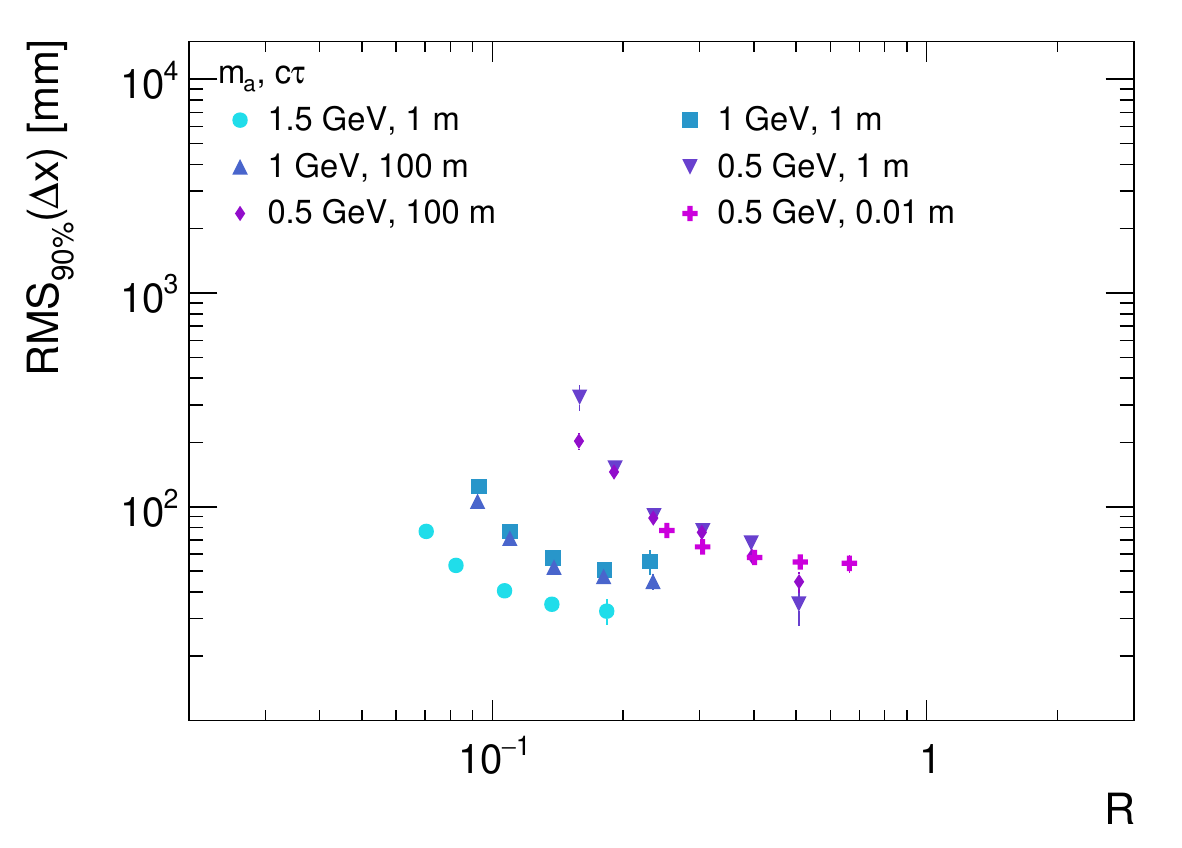}\hfill
  \includegraphics[width=0.48\textwidth]{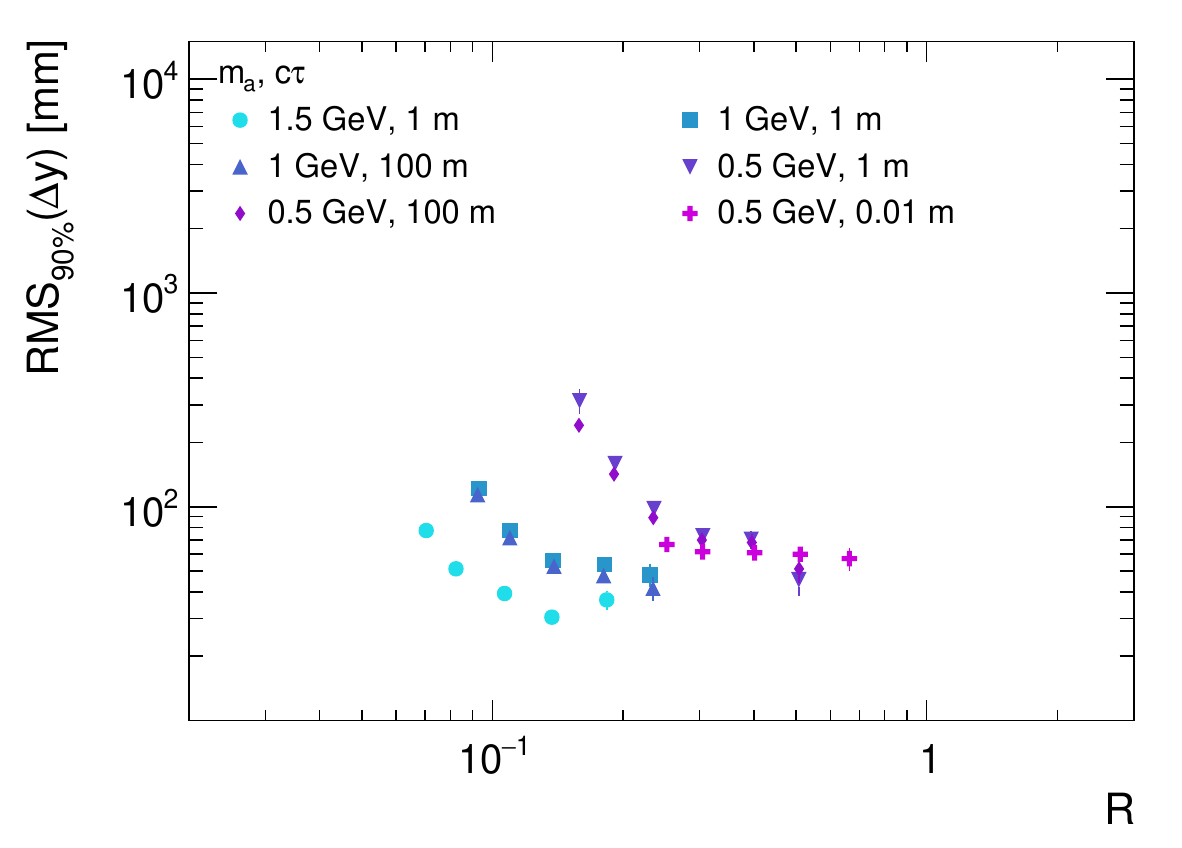}
  \caption{Mass resolution (top left, Gaussian core), relative longitudinal vertex resolution (top right), and transverse vertex resolutions in $x$ (bottom left) and $y$ (bottom right) in mm, in bins of $R$, eq.~\eqref{eq:R}, for the six benchmarks. The vertex resolutions are $\text{RMS}_{90}$.}
  \label{fig:rcurve}
\end{figure}

The vertex is fixed by the two photon lines, so both the longitudinal resolution relative to the decay distance $L$ and the mass resolution scale with the ratio of the angular uncertainty to the opening angle. We define for each event
\begin{equation}
  R=\frac{\sqrt{s(E_1)^2+s(E_2)^2}}{\theta_\text{true}},
  \label{eq:R}
\end{equation}
where $s(E)\approx6.2\mrad\,(E/10\,\text{GeV})^{-0.8}$ is the direction resolution of isolated ALP photons (section~\ref{sec:direction}). Plotted against $R$, the six benchmarks fall on one curve, $\smm\approx\text{RMS}_{90}(\Delta z/L)\approx R$ (figure~\ref{fig:rcurve}): per bin of $R$, the largest and smallest mass resolutions differ by a factor of 1.07--1.74 (1.05--1.32 on the validation sample), whereas against the opening angle alone they differ by up to a factor of 4.8. The per-bin fits use 40--100 events each; the largest spread, a factor of 1.91 in the highest bin ($R=0.47$--0.61), comes from a single fit at 0.5\,GeV, $\ctau=1$\,m. Figure~\ref{fig:rcurve} also shows the transverse resolutions, which are not divided by $L$. The mass and lifetime of the ALP only determine where on the curve its events lie (table~\ref{tab:rcurve}): the median $R$ is 0.08 at 1.5\,GeV, 0.22 at 0.5\,GeV, and 0.28 at $\ctau=0.01$\,m, where energetic ALPs decay far upstream with small opening angles. This universality follows from a reconstruction without mass hypothesis. The largest deviation is at low $R$ (0.125--0.163), where the mass resolution of the 0.5\,GeV benchmarks (21.2\% and 18.8\%) exceeds that at 1--1.5\,GeV (12.2--14.3\%), and less so on the validation sample (16.6\% and 16.3\% against 12.6--14.7\%). The excess is in the angle: with the true energies the widths are 18.8\% and 19.0\% against 11.4--13.6\%, while the energies contribute 3.6\% and 2.9\%. There the directions of the soft photons are a few percent worse than the power law used for $s(E)$.

\begin{table}[htbp]
  \centering
  \caption{Opening angle, decay distance to the calorimeter, relative longitudinal vertex resolution ($\text{RMS}_{90}$ of $\Delta z/L$) and $R$ per benchmark; the mass resolution is in table~\ref{tab:vertex}.}
  \label{tab:rcurve}
  \begin{tabular}{ccccc}
    \toprule
    $m$ [GeV], $\ctau$ [m] & median $\theta$ [mrad] & median $L$ [m] & $\text{RMS}_{90}(\Delta z/L)$ & median $R$ \\
    \midrule
    1.5, 1    & 46.1 & 40.9 & 7.5\%  & 0.082 \\
    1, 1      & 41.5 & 40.3 & 10.9\% & 0.118 \\
    1, 100    & 44.5 & 34.3 & 11.1\% & 0.117 \\
    0.5, 1    & 32.0 & 40.1 & 20.4\% & 0.220 \\
    0.5, 100  & 34.6 & 35.6 & 19.2\% & 0.219 \\
    0.5, 0.01 & 8.7  & 61.6 & 21.4\% & 0.281 \\
    \bottomrule
  \end{tabular}
\end{table}

\subsection{Vertex uncertainties}

With the scale factor $K$ of section~\ref{sec:dirfit}, the pulls of the vertex $z$ have widths of 0.87--1.16 per benchmark. They depend on the energy of the softer photon, from 1.31 at 1--5\,GeV to 0.72 above 50\,GeV, so the per-event uncertainty is too small for soft and too large for hard photons.

\subsection{Effect of the readout}

Table~\ref{tab:readoutcmp} compares the desaturated readout with the ideal one on the same events. At five benchmarks the vertex and mass resolutions agree within about 3\%. At $\ctau=0.01$\,m, where 90\% of the events contain a photon above 70\,GeV, the transverse resolution is 4--6\% and the longitudinal resolution 5\% worse, reflecting the direction loss of hard photons (table~\ref{tab:hardslope}). The fractions of good vertices agree within 0.4 points.

\begin{table}[htbp]
  \centering
  \caption{Resolutions of the desaturated readout relative to the readout without saturation, on events with a good vertex in both, with widths taken as half the 16--84\% interval. The mass resolution is divided by each readout's mass scale. Uncertainties 0.008--0.016.}
  \label{tab:readoutcmp}
  \begin{tabular}{ccccc}
    \toprule
    $m$ [GeV], $\ctau$ [m] & $\sigma_x$ & $\sigma_y$ & $\sigma_z$ & $\smm$ \\
    \midrule
    1.5, 1    & 1.013 & 1.008 & 1.007 & 1.030 \\
    1, 1      & 1.015 & 1.018 & 1.002 & 0.996 \\
    1, 100    & 1.032 & 1.005 & 1.015 & 1.015 \\
    0.5, 1    & 1.016 & 1.013 & 0.989 & 0.983 \\
    0.5, 100  & 1.006 & 0.994 & 0.992 & 1.005 \\
    0.5, 0.01 & 1.056 & 1.040 & 1.048 & 1.028 \\
    \bottomrule
  \end{tabular}
\end{table}

\subsection{Reconstruction efficiency}
\label{sec:efficiency}

Table~\ref{tab:effchain} provides the efficiency of the reconstruction in stages, each relative to the previous one; the selection that follows is the subject of section~\ref{sec:selection}. Both photons cross the front face in 56--65\% of the generated events, and in 99\% at $\ctau=0.01$\,m. Of these, exactly two photons are reconstructed and matched to the true ones in 92.5--97.6\%, and a good vertex is found in 94.3--99.0\% of those, or 86.0\% at $\ctau=0.01$\,m. A mass window of $\pm2\sigma$ around the peak of the training sample retains 90--94\%. Weighting changes the acceptance, through the distributions of decay position and energy; for the reconstruction stages, weighted and unweighted values agreed within 0.7 points in a check with the readout without saturation.

The vertices lost after both photons are found are flagged at the upstream edge of the $z$ scan. There the two measured lines are nearly parallel, because the opening angle is small compared with the angular uncertainties. A decay-volume constraint would recover part of them, at the price of an assumption on the decay position.

\begin{table}[htbp]
  \centering
  \caption{Efficiency in stages (test samples, unweighted; last column weighted). Each stage is relative to the previous one, except the cumulative ``good vertex / acceptance''. Acceptance: both photons cross the front face. Two photons: exactly two reconstructed photons, both found. Absolute statistical uncertainties: 0.1--0.5\%.}
  \label{tab:effchain}
  \begin{tabular}{ccccccc}
    \toprule
    & & two & good & good vertex & mass & acceptance \\
    $m$ [GeV], $\ctau$ [m] & acceptance & photons & vertex & / acceptance & window & (weighted) \\
    \midrule
    1.5, 1    & 56.5\% & 97.6\% & 99.0\% & 96.6\% & 90.7\% & 64.4\% \\
    1, 1      & 56.2\% & 96.6\% & 98.4\% & 95.1\% & 90.0\% & 64.3\% \\
    1, 100    & 62.5\% & 95.8\% & 98.5\% & 94.3\% & 90.1\% & 42.8\% \\
    0.5, 1    & 60.5\% & 93.2\% & 94.3\% & 87.9\% & 90.5\% & 66.8\% \\
    0.5, 100  & 65.2\% & 92.5\% & 94.6\% & 87.5\% & 92.3\% & 40.0\% \\
    0.5, 0.01 & 98.7\% & 94.5\% & 86.0\% & 81.2\% & 93.7\% & 99.8\% \\
    \bottomrule
  \end{tabular}
\end{table}

\section{Vertex selection}
\label{sec:selection}

In a search, the reconstructed vertex serves three purposes: the decay must lie inside the decay volume, the two photons must come from a common point, and the reconstructed ALP must point back to the target. The SHiP selection of ref.~\cite{Climescu:2026cascade} expresses these as a fiducial requirement, a requirement on the distance of closest approach of the two daughters, and a requirement on the impact parameter at the target. This section applies them to the calorimeter-only vertex and shows how they must be adapted to its resolution.

\subsection{Impact parameter and distance of closest approach}
\label{sec:ipdoca}

The impact parameter (IP) is the distance from the beam axis at which the line through the vertex $\vec v$ along the reconstructed ALP momentum crosses the target plane, $z=0$:
\begin{equation}
  \text{IP}=\left|\,\vec v_\perp-v_z\,\frac{\vec p_\perp}{p_z}\right|,\qquad \vec p=\sum_{i=1,2}E_i\,\hat u_i ,
  \label{eq:ip}
\end{equation}
where $\hat u_i$ is the unit vector along the direction of photon $i$ and $\perp$ denotes the $(x,y)$ components. Since every ALP is produced in the target, the true IP is zero and its measured distribution is the pointing resolution. The distance of closest approach (DOCA) is the shortest distance between the two photon lines in three dimensions. It measures how well the lines intersect and does not depend on the vertex fit.

\begin{figure}[htbp]
  \centering
  \includegraphics[width=0.48\textwidth]{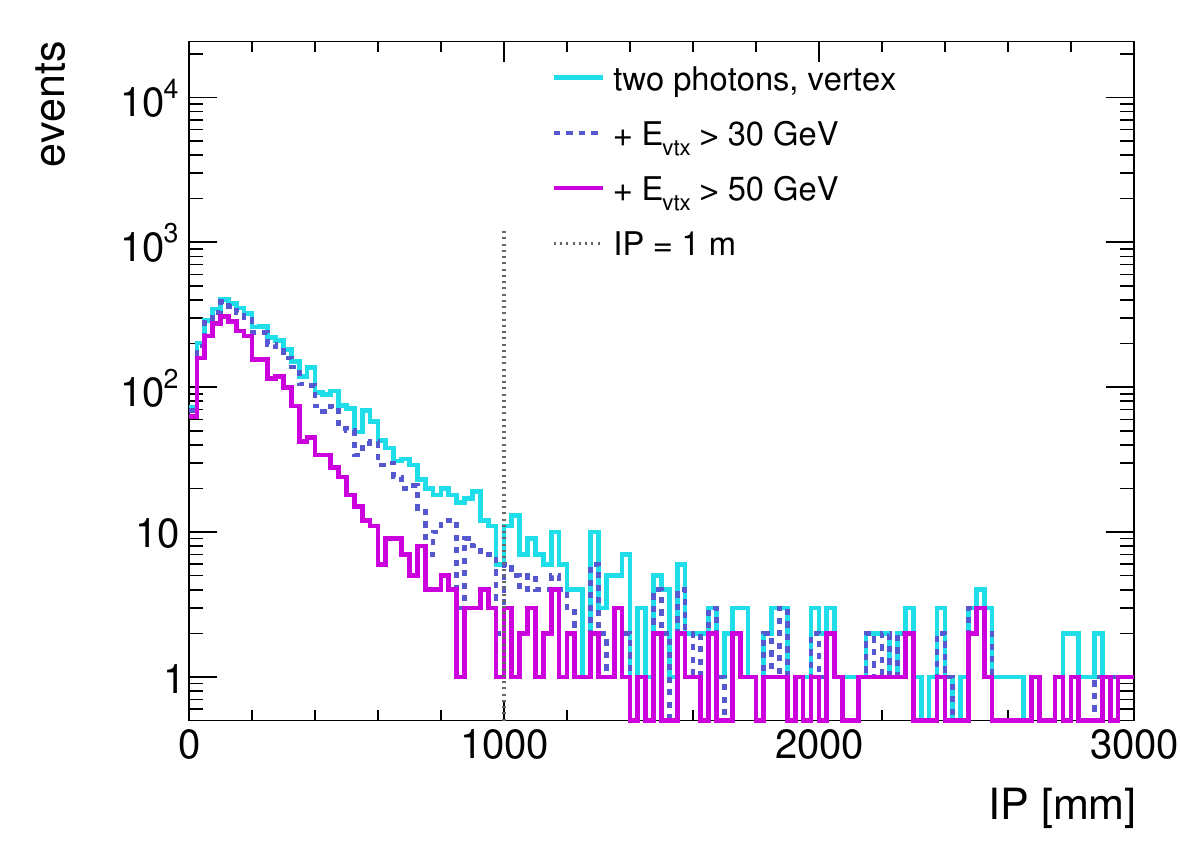}\hfill
  \includegraphics[width=0.48\textwidth]{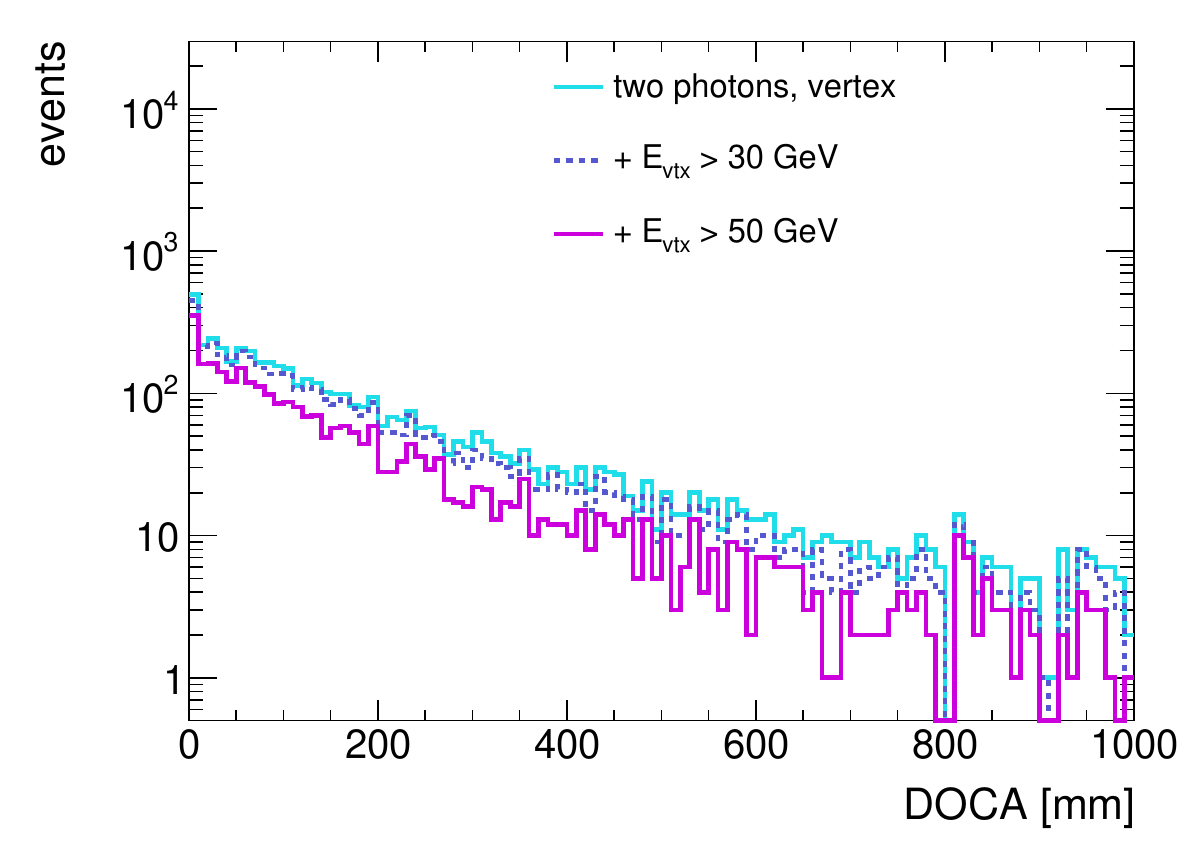}
  \caption{Impact parameter at the target (left) and distance of closest approach of the two photon lines (right) for $m=1$\,GeV, $\ctau=1$\,m, in events with two reconstructed photons and a vertex, without and with the requirements $E_\text{vtx}>30$ and $>50$\,GeV.}
  \label{fig:ipdoca}
\end{figure}

The IP has a median of 127--337\,mm and a 90\% quantile of 0.5--1.3\,m, so a requirement IP $<1$\,m keeps 85--96\% of the events (table~\ref{tab:ipdoca}, figure~\ref{fig:ipdoca}). The DOCA has a median of 100--186\,mm: for two photon lines measured in a calorimeter it is set by the angular resolution, and a requirement of 1\,cm, adequate for tracks, would reject most of the signal. IP and DOCA are only weakly correlated (rank correlation 0.1--0.3) and carry partly independent information.

\subsection{Fiducial region: decay volume or window}
\label{sec:fiducial}

The decay volume is a frustum whose cross-section grows from $1\times3$\,m$^2$ at $z=33$\,m to $4\times6$\,m$^2$ at $z=83$\,m. Two fiducial regions are compared, both restricted to $38<z<78$\,m.
\begin{itemize}
  \item \textbf{Volume (FV):} the frustum shrunk by 50\,mm transversely and by 5\,m at each end. Its transverse half-widths grow by 30\,mm per metre of $z$, so the boundary applied to an event depends on its reconstructed $z$. A vertex from tracks, with a resolution of centimetres, can use this boundary directly. For the calorimeter vertex, a longitudinal error of 3--13\,m moves the boundary by 0.1--0.4\,m, more than the transverse resolution, so events near the walls are accepted or rejected according to their $z$ error.
  \item \textbf{Window (FW):} $|x|<0.5$\,m and $|y|<1.5$\,m at every $z$. This is the cross-section of the decay volume at its entrance, which lies inside the volume at all larger $z$. A vertex inside the window is inside the decay volume transversely whatever its reconstructed $z$, so the transverse requirement no longer depends on the longitudinal resolution, at the price of the acceptance near the walls of the wider downstream part.
  \item \textbf{Window shrunk by $1\sigma$ (FW$-1\sigma$):} the window reduced on each side by the transverse vertex resolution of the benchmark (half the 16--84\% interval, 62--133\,mm), measured on the training sample. With the window alone, a vertex that lies just outside it, close to the walls of the decay volume where interactions in the walls are a source of background, can still be reconstructed inside it. Shrinking the window by $1\sigma$ makes such migration rare, at a cost of 3--7 points of efficiency.
\end{itemize}
In all cases the longitudinal requirement still acts on the reconstructed $z$, with the resolution of table~\ref{tab:vertex}.

\subsection{Selections}
\label{sec:routes}

In SHiP, the main background to two-photon final states is expected from $\pi^0$ decays in deep-inelastic scattering (DIS) of muons and neutrinos~\cite{SHiP:2025ica}. The selections below are adapted from those designed to keep this background negligible~\cite{Climescu:2026cascade}; this paper does not evaluate the background itself. DIS produces few energetic photons, so for energetic ALPs the requirements could be loosened, in particular on the longitudinal vertex position, whose resolution is poorest for the small opening angles of energetic ALPs (table~\ref{tab:vertex}).

\begin{figure}[htbp]
  \centering
  \includegraphics[width=0.48\textwidth]{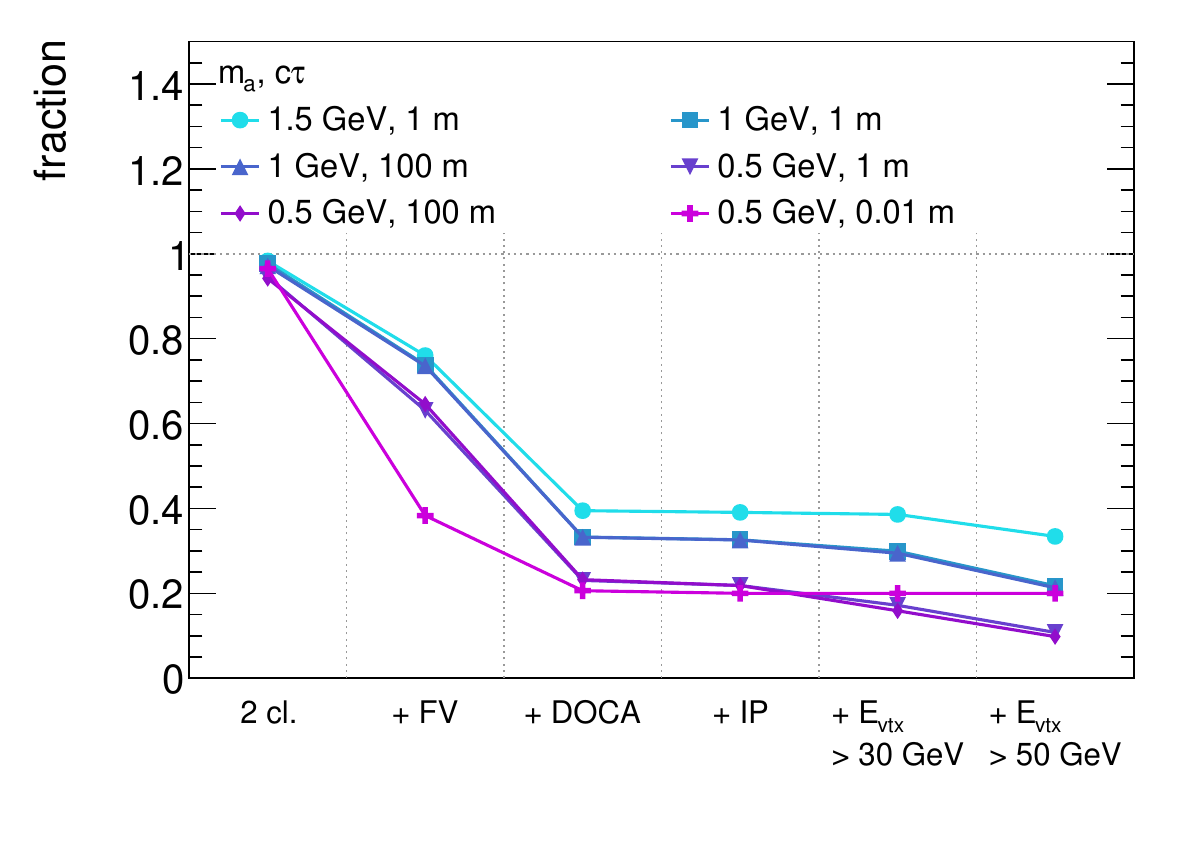}\hfill
  \includegraphics[width=0.48\textwidth]{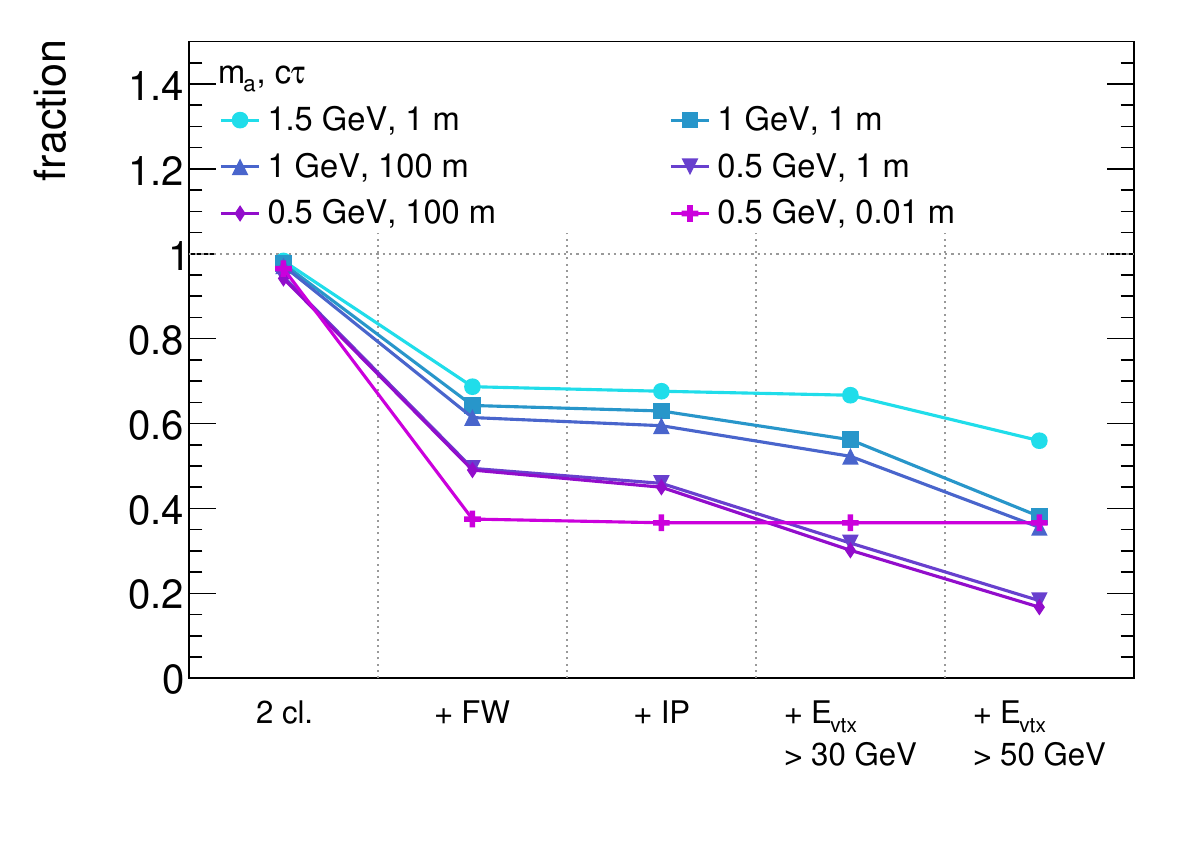}
  \caption{Selections for the six benchmarks: selection~A, with the decay volume and the DOCA requirement (left), and selection~C, with the window and the IP requirement (right).}
  \label{fig:routes}
\end{figure}

Starting from the events with two reconstructed photons and a fitted vertex (``2\,cl.''), four selections apply the requirements in order (table~\ref{tab:cutflow}, figure~\ref{fig:routes}):
\begin{enumerate}[label=\Alph*.]
  \item FV, DOCA $<100$\,mm, IP $<1$\,m, $E_\text{vtx}$: the selection of ref.~\cite{Climescu:2026cascade}, with the DOCA requirement relaxed from 1\,cm;
  \item FW, DOCA $<100$\,mm, IP $<1$\,m, $E_\text{vtx}$;
  \item FW, IP $<1$\,m, $E_\text{vtx}$: no DOCA requirement;
  \item FW, $E_\text{vtx}$: neither DOCA nor IP,
\end{enumerate}
where $E_\text{vtx}=E_1+E_2$ is the sum of the reconstructed photon energies, required to exceed 30 or 50\,GeV. Thresholds of 1 and 10\,GeV remove at most 0.6 points anywhere and are not shown. Since the desaturated energy response is linear within 0.5\% up to 150\,GeV (section~\ref{sec:energy}), these thresholds act on the true energy.

The volume keeps 63--76\% of the reconstructed vertices in acceptance, and 38\% at $\ctau=0.01$\,m, where the decays occur at the entrance of the decay volume, well within $\sigma_z$ of its boundary. The window is tighter by 7--16 points, but by only one point at $\ctau=0.01$\,m, and shrinking it by $1\sigma$ costs a further 3--7 points (0.6 at $\ctau=0.01$\,m). A DOCA requirement at its median value keeps only 37--54\% of the events in the window; it accounts for the factor of 1.9--2.6 between selections~B and~C. After the fiducial requirement, IP $<1$\,m costs only 1--4 points. The energy thresholds remove most at 0.5\,GeV with $\ctau=1$ and 100\,m: after the window and the IP requirement, $E_\text{vtx}>30$\,GeV removes 1--33\% of the events and $E_\text{vtx}>50$\,GeV 17--63\%, and neither removes any at $\ctau=0.01$\,m, where every event exceeds 50\,GeV.

With the generator weights, the fractions agree with the unweighted ones within about two percent at $\ctau=1$\,m before the energy thresholds. At $\ctau=100$\,m the weights favour softer ALPs: the weighted fractions are lower already after the window (56.6\% against 61.4\% at 1\,GeV), and much lower after the energy thresholds; selection~C ends at 20.0\% weighted against 35.5\% unweighted at 1\,GeV, and at 6.1\% against 16.7\% at 0.5\,GeV.

Without a DOCA requirement, the calorimeter vertex retains 37--68\% of the events in acceptance after the window and the IP requirement (selection~C); with the DOCA requirement adapted from tracks, 20--39\% with the volume (selection~A) and 18--36\% with the window (selection~B). For a calorimeter-only search the window with the IP requirement (selection~C) is therefore the natural selection: it keeps the fiducial requirement independent of the poor longitudinal resolution, and the IP provides the pointing to the target, which the weakly correlated DOCA does not replace.

\begin{table}[htbp]
  \centering
  \caption{Impact parameter and DOCA for events with two reconstructed photons and a vertex.}
  \label{tab:ipdoca}
  \begin{adjustbox}{max width=\textwidth}
  \begin{tabular}{cccccc}
    \toprule
    $m$ [GeV], $\ctau$ [m] & IP median [mm] & IP 90\% [mm] & IP $<1$\,m & DOCA median [mm] & Spearman $\rho$ \\
    \midrule
    1.5, 1    & 175 & 525  & 96.2\% & 100 & 0.29 \\
    1, 1      & 220 & 678  & 94.6\% & 127 & 0.28 \\
    1, 100    & 232 & 783  & 92.9\% & 122 & 0.31 \\
    0.5, 1    & 322 & 1170 & 87.4\% & 186 & 0.31 \\
    0.5, 100  & 337 & 1310 & 85.4\% & 183 & 0.31 \\
    0.5, 0.01 & 127 & 498  & 93.7\% & 109 & 0.10 \\
    \bottomrule
  \end{tabular}
  \end{adjustbox}
\end{table}

\begin{table}[htbp]
  \centering
  \caption{Selections: cumulative fractions (\%) of the events with both photons in acceptance (first row: acceptance as a fraction of the generated events). Each selection starts from two reconstructed photons with a fitted vertex (2\,cl.). Test samples, unweighted; statistical uncertainties at most 0.7 points.}
  \label{tab:cutflow}
  \small
  \begin{adjustbox}{max width=\textwidth}
  \begin{tabular}{lcccccc}
    \toprule
    $m$ [GeV], $\ctau$ [m] & 1.5, 1 & 1, 1 & 1, 100 & 0.5, 1 & 0.5, 100 & 0.5, 0.01 \\
    \midrule
    in acceptance (\% of generated) & 56.5 & 56.2 & 62.5 & 60.5 & 65.2 & 98.7 \\
    2\,cl. & 98.3 & 97.7 & 97.1 & 94.6 & 94.2 & 96.5 \\
    \midrule
    \textbf{selection A}: + FV& 76.0 & 73.8 & 73.6 & 63.1 & 64.6 & 38.3 \\
    \quad + DOCA $<100$\,mm     & 39.5 & 33.3 & 33.2 & 23.0 & 23.2 & 20.6 \\
    \quad + IP $<1$\,m          & 39.1 & 32.6 & 32.6 & 21.8 & 21.8 & 20.0 \\
    \quad + $E_\text{vtx}>30$\,GeV & 38.6 & 29.9 & 29.4 & 17.2 & 15.9 & 20.0 \\
    \quad + $E_\text{vtx}>50$\,GeV & 33.4 & 21.8 & 21.3 & 10.8 & 9.8 & 20.0 \\
    \midrule
    \textbf{selections B--D}: + FW& 68.7 & 64.3 & 61.4 & 49.4 & 49.0 & 37.5 \\
    \textbf{selection B}: + DOCA $<100$\,mm & 36.4 & 29.5 & 28.7 & 18.6 & 18.2 & 20.2 \\
    \quad + IP $<1$\,m          & 36.1 & 29.2 & 28.3 & 17.9 & 17.5 & 19.8 \\
    \quad + $E_\text{vtx}>30$\,GeV & 35.8 & 27.3 & 26.2 & 14.8 & 13.9 & 19.8 \\
    \quad + $E_\text{vtx}>50$\,GeV & 31.6 & 20.5 & 19.8 & 9.7 & 9.2 & 19.8 \\
    \textbf{selection C}: + IP $<1$\,m & 67.6 & 63.0 & 59.5 & 45.9 & 45.0 & 36.6 \\
    \quad + $E_\text{vtx}>30$\,GeV & 66.7 & 56.2 & 52.3 & 31.8 & 30.1 & 36.6 \\
    \quad + $E_\text{vtx}>50$\,GeV & 56.0 & 38.1 & 35.5 & 18.3 & 16.7 & 36.6 \\
    \textbf{selection D}: + $E_\text{vtx}>30$\,GeV & 67.6 & 57.0 & 53.2 & 32.8 & 31.1 & 37.5 \\
    \quad + $E_\text{vtx}>50$\,GeV & 56.7 & 38.6 & 36.1 & 18.9 & 17.4 & 37.5 \\
    \midrule
    FW$-1\sigma$ & 66.1 & 60.3 & 57.6 & 42.2 & 42.0 & 36.9 \\
    \quad + IP $<1$\,m & 65.1 & 59.4 & 55.9 & 39.3 & 38.8 & 36.2 \\
    \bottomrule
  \end{tabular}
  \end{adjustbox}
\end{table}

\section{Robustness and limitations}
\label{sec:limits}

\subsection{Knowledge of the SiPM response}
\label{sec:neff}

The desaturation needs the effective pixel count of each SiPM type to a few percent which can be measured in the laboratory. To test this, the saturated digitisation was desaturated with $\Neff$ scaled by a factor between 0.90 and 1.10 (validation sample, $m=1$\,GeV, $\ctau=1$\,m). An error of $+5\%$ on $\Neff$ shifts the mass by $-5\%$. Repeating the energy calibration with the wrong $\Neff$ restores the scale, but the inversion is then wrong in each readout: the energy width of photons above 70\,GeV grows from 3.8\% to 5--6\%, and the mass resolution by 1--3\%. Vertex resolutions change by at most 3\% and photon finding by at most 0.15\%.

\subsection{Limitations}

The main limitation of the readout is the pixel count of the thin-bar SiPMs. Their irreversible saturation sets the energy width above about 40\,GeV and the direction resolution above about 80\,GeV (sections~\ref{sec:energy} and~\ref{sec:direction}), and the onset scales with the pixel count. This however does not dominate directionality resolution and may be improved by taking SiPMs with more pixels. Dead material between the modules is not simulated.

Two photons closer than 125\,mm on the front face are not resolved within the current algorithm, and a soft photon next to a hard one is found less often (section~\ref{sec:pairs}). Photons with a slope above 0.08 in one view, about 1\% of the ALP photons, are lost or fitted to be too shallow. Only events with exactly two photons are vertexed. This can be addressed with improvements in the reconstruction algorithm which are most crucial for the closest photon pairs, where the ALP energy is typically high and reconstruction can thus be made through energy alone. Finally, this study concerns the signal: the rejection of backgrounds with the IP, the DOCA, the mass and timing is not addressed.

With SiPMs with more pixels, the ADC range would become the limit instead. The CALOROC1b chip~\cite{Dumas:2025dhq} is therefore under study for the SplitCal, together with a newer version of the KLauS chip assumed here.

\section{Outlook}
\label{sec:outlook}

\paragraph{Photon directions from machine learning.} The vertex and mass are limited by the photon directions and gradient-boosted trees~\cite{Chen:2016xgb} have been found to only marginally improve the resolution. A model working from the hits themselves, integrated more deeply into the reconstruction, could perhaps yield a larger improvement.

\paragraph{Kinematic decay distance.} If the mass is known, as for a $\pi^0$ in a final state with more photons, or in a fit under a signal hypothesis, the decay distance follows from the energies instead of the angles: $L=d/(r\,\theta_m)$ \cite{NA48:2002zsx}, with $d$ the photon separation at the calorimeter, $\theta_m=\arccos\left(1-m^2/2E_1E_2\right)$ the opening angle implied by the mass, and $r\to1$ a geometric factor at small slopes. With the generated mass this gives $\sigma(\Delta z)=0.84$--1.06\,m (2.5\,m at $\ctau=0.01$\,m) with the desaturated readout and 0.62--0.94\,m (1.3\,m) without saturation, four to nine times less than for the vertex from the directions on the same events (widths as half the 16--84\% interval). The estimator needs the mass to well below 1\% and benefits directly from a better high-energy response, but it adds no information to an individual event of unknown mass.

\paragraph{Higher photon counts and mixed states.} In most models, GeV-scale particles decay mainly to final states with several particles, often fully neutral~\cite{Kryshtal:2026bhq,Ovchynnikov:2025gpx,Kyselov:2024dmi,DallaValleGarcia:2023xhh}, for which a calorimeter vertex is essential. Since vertexing works for two photons, it can also be applied to such final states whenever two of their photons reach the calorimeter. Combined with a tracker, it also enables mixed final states with one track and one photon, and complements the tracker for final states with at least two tracks in acceptance. This will be the topic of future work.

\section{Conclusions}
\label{sec:conclusions}

We have presented a reconstruction of ALP decays to two photons in the SplitCal calorimeter that uses the calorimeter alone and no assumption on the parent mass, lifetime or photon multiplicity, with a readout that includes SiPM pixel saturation and its correction. Single photons are found with an efficiency of 95.7\% and measured with an energy resolution of $8.2\%/\sqrt{E}\oplus1.5\%\oplus64\,\text{MeV}/E$ up to 40\,GeV. For ALPs of 0.5--1.5\,GeV, a vertex is found in 81--97\% of the events with both photons in acceptance, with a longitudinal resolution of 2.9--13\,m and a transverse resolution of 54--119\,mm ($\text{RMS}_{90}$), and a mass resolution of 8.5--26\%. These resolutions are set by the photon directions and follow a single curve in the ratio of the direction resolution to the opening angle for all benchmarks. Desaturation recovers the energy and direction measurement of all but the hardest photons; above about 80\,GeV the irreversible saturation of the thin-bar SiPMs remains, which makes their pixel count the main hardware lever. Since the pointing resolution is set by the directions, the distance of closest approach of two calorimeter photons is of order 10\,cm, and selection requirements designed for tracks must be adapted accordingly.

\acknowledgments
The authors are members of the SHiP collaboration. This publication reflects the views of the authors and not the SHiP collaboration. M. Climescu has received support from the FWO, under grant no. 12A4O26N (Belgium).

\bibliographystyle{JHEP}
\bibliography{references}

\end{document}